\PassOptionsToPackage{monochrome}{xcolor}
\documentclass[11pt]{article}

\usepackage[margin=1in]{geometry}
\usepackage[T1]{fontenc}
\usepackage{newtxtext,newtxmath}
\usepackage{microtype}
\usepackage{setspace}
\usepackage{amsmath}
\usepackage{graphicx}
\usepackage{xcolor}
\usepackage[normalem]{ulem}
\definecolor{proposedpink}{HTML}{D02080}
\newcommand{\pinkaddition}[1]{\textcolor{proposedpink}{#1}}
\definecolor{proposedpurple}{HTML}{6A3093}
\newcommand{\purpleaddition}[1]{\textcolor{proposedpurple}{#1}}
\definecolor{proposedorange}{HTML}{A64B00}
\newcommand{\orangeaddition}[1]{\textcolor{proposedorange}{#1}}

\definecolor{reviewdarkred}{HTML}{8B0000}
\definecolor{notesborrowedblue}{HTML}{17365D}
\newcommand{\notesblue}[1]{\textcolor{notesborrowedblue}{#1}}
\definecolor{priorityburntorange}{HTML}{B04A16}
\definecolor{reviewdarkgreen}{HTML}{006400}
\newcommand{\greenreview}[1]{\textcolor{reviewdarkgreen}{#1}}

\newcommand{\redreview}[1]{\textcolor{reviewdarkred}{#1}}
\newcommand{\listedreview}[1]{\redreview{#1}}
\usepackage{booktabs}
\usepackage{threeparttable}
\usepackage{longtable}
\usepackage{dcolumn}
\usepackage{array}
\usepackage{makecell}
\usepackage{tabularx}
\usepackage{float}
\usepackage{placeins}
\usepackage{needspace}
\usepackage{caption}
\usepackage{enumitem}
\usepackage{fvextra}
\usepackage[round,authoryear]{natbib}
\usepackage{xurl}
\usepackage[hidelinks]{hyperref}
\usepackage[nameinlink,noabbrev]{cleveref}
\hypersetup{pdftitle={From Prompt to Portfolio},pdfauthor={Valerie Baldinger},pdfdisplaydoctitle=true}
\newcommand{\latestversionblue}[1]{\begingroup\pdfcolorstack 0 push{0 0 0.6 rg 0 0 0.6 RG}#1\pdfcolorstack 0 pop\endgroup}
\newcommand{\currentpurpleaddition}[1]{\begingroup#1\endgroup}

\newcommand{\restorednumber}[1]{#1}

\makeatletter
\let\revieworiginaloddfoot\@oddfoot
\def\@oddfoot{\pdfcolorstack 0 push{0 g 0 G}\revieworiginaloddfoot\pdfcolorstack 0 pop}
\let\@evenfoot\@oddfoot
\makeatother
\newcommand{\sym}[1]{\rlap{\textsuperscript{#1}}}
\newcommand{\omitReportedPValues}{}
\newcommand{\omitSupplementaryObservationCounts}{}
\newcommand{\paperfigwidth}{0.94\textwidth}

\newcommand{\appendixIdiosyncraticVolatilityFigure}{%
\begin{figure}[!htbp]
\centering
\includegraphics[width=4.9in]{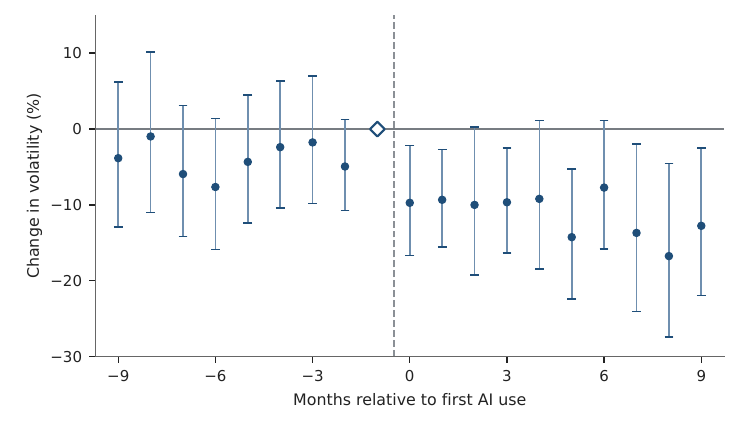}
\caption{Idiosyncratic volatility of purchases following AI adoption}
\label{fig:idiosyncratic_volatility_fe}
\begin{minipage}{\paperfigwidth}
\footnotesize\textit{Notes:} {\color{black} This figure plots the estimated coefficients and \redreview{95 percent} confidence intervals from \redreview{stacked event-study} regressions. The dependent variable is the log of \redreview{purchase-dollar-weighted annualized residual volatility of purchased securities, estimated using an MSCI World raw-return OLS market model}. \redreview{The coefficients are transformed to exact percentage effects.} The omitted period is \redreview{month $-1$}. All regressions include \redreview{stack-by-individual and stack-by-calendar-month} fixed effects. Standard errors are double-clustered by \redreview{individual and calendar month}.}
\end{minipage}
\end{figure}
}

\title{From Prompt to Portfolio:\\Generative AI and Retail Investment\thanks{I would like to thank Arpit Gupta, Toomas Laarits, Indira Puri, and Olivier Wang for their support and guidance. I also thank Ian D'Souza, Alan Moreira, Johannes Stroebel, and Lingxuan Wu for helpful comments.}\hspace{0.4em}\thanks{I thank Mezzi.com for providing access to the de-identified data used in this paper. I served as an unpaid contractor for Mezzi and have no financial interest in the company.}}
\author{Valerie Baldinger\thanks{New York University, Stern School of Business. Email: \href{mailto:vlb7599@stern.nyu.edu}{vlb7599@stern.nyu.edu}.}}
\date{September 10, 2026\\[0.3em]
{\normalsize\href{https://valeriebaldinger.github.io/papers/from-prompt-to-portfolio/}{\latestversionblue{Click here for latest version}}}}

\begin{document}
\maketitle
\thispagestyle{empty}

\begingroup
\singlespacing
\begin{center}
\begin{minipage}{0.86\textwidth}
\begin{center}
\textbf{Abstract}
\end{center}
\vspace{-0.5em}
\noindent
Generative AI has become one of the most rapidly adopted technologies, and this adoption extends to financial advice. \orangeaddition{Do individuals act on this advice?} I study the staggered adoption of generative AI for financial advice by retail investors and its effects on their investment decisions and portfolio allocations. AI advice shifts new investment \orangeaddition{away from individual stocks and} toward low-cost index funds, with corresponding changes in portfolio holdings. Using data linking investors' prompts and AI answers to their transactions and portfolio holdings, I find high rates of advice implementation.

\end{minipage}
\end{center}
\endgroup
\clearpage

\section{Introduction}

Generative AI adoption is spreading at historic speed, outpacing that of the personal computer and the internet \citep{BickBlandinDeming2026,Lynch2026AIIndex}. This adoption extends to financial advice. According to a recent Investing.com survey, nearly two-thirds of U.S. retail investors have used generative-AI tools to assist with investment decisions (Investing.com 2026).

\purpleaddition{Do \redreview{individuals} act on the \redreview{advice} they receive from generative AI? Current research on generative AI focuses on \redreview{what people ask \citep{ChatterjiEtAl2025,HandaEtAl2025}} and on evaluating \redreview{AI-generated} answers \redreview{\citep{PatwardhanEtAl2025,AppelEtAl2026,NgangoueSchotterWang2026}.} In the context of financial advice, \citet{ChoukhmaneEtAl2026} collect questions that survey participants would ask AI, evaluate the recommendations AI provides in response, and simulate the effects of following that advice.}

\purpleaddition{In this paper, I use data that links retail investors' prompts and generative AI answers to their transactions and portfolio holdings, provided by Mezzi, a wealth-management platform serving U.S. retail investors. To my knowledge, this is the first study to examine transaction- and portfolio-level evidence on the effects of generative AI financial advice. Using a local LLM to encode the advice supplied in response to investor-initiated prompts, I find that buy recommendations are concentrated in low-fee, diversified index funds.} \currentpurpleaddition{The linked data allow me to match AI recommendations to investors' subsequent transactions, and I find high rates of advice implementation.}

\currentpurpleaddition{Identifying the causal impact of generative AI advice is challenging because investors choose whether and when to seek advice, as well as what to ask about. I address this identification challenge using two complementary identification strategies.}

\purpleaddition{First, I study the staggered adoption of generative AI for financial advice by retail investors and its effects on their investment decisions and portfolio allocations, following the introduction of a generative AI financial assistant on Mezzi in November 2024. I find that investors shift new investment away from individual stocks and toward these funds after adoption, with corresponding changes in portfolio holdings. \redreview{The idiosyncratic risk of new purchases is lower following adoption.} Second, I complement the staggered difference-in-differences design with a difference-in-differences design exploiting platform-side changes in AI advice.}

I have three main findings.\par\nopagebreak[4]

\currentpurpleaddition{First, I find high rates of implementation of generative AI advice. The advice predominantly recommends funds: 85.0 percent of ticker-level buy recommendations concern ETFs or mutual funds, compared with 15.0 percent for individual stocks. This pattern is consistent across time and models. Linking ticker-level recommendations to subsequent transactions, I find that 36.2 percent of buy-advice answers are followed by a purchase of at least one recommended security within ten trading days. Further, at the end of my sample period, 30.6 percent of investors hold at least one security introduced to them by generative AI.}

\currentpurpleaddition{Second,} the primary staggered-adoption design finds that investors shift toward passive funds following adoption, with a 7.60-percentage-point increase in their share of purchases and a 2.73-percentage-point increase in their share of month-end equity holdings. I find no evidence that this shift is offset by riskier individual-stock purchases; the idiosyncratic risk of new purchases is lower following adoption. Purchased funds also have lower expense ratios. This result is robust to alternative staggered-adoption estimators, passive-fund definitions, purchase-activity requirements, and adoption-cohort groupings.

\greenreview{Investors' allocation to funds changes with exogenous shifts in AI recommendations. Using a difference-in-differences design, I find that the fund share of purchases increases among exposed investors relative to non-users when ticker-specific buy recommendations become more frequent. This complements my main staggered-DID design.}

\greenreview{Taken together, the two designs show that generative AI shifts retail investment, and that overall, it improves diversification by reducing individual-stock exposure and increasing the share in diversified funds.}

Third, I study the mechanisms that lead to this shift. \citet{BhattacharyaEtAl2012} show that even free, unbiased financial advice has low take-up and limited implementation. I then investigate which mechanisms and features of generative AI advice may help overcome the low implementation documented for other forms of financial advice. Implementation is higher when answers are more personalized. These findings suggest that personalized advice may help investors recognize concentration risk in their existing holdings and direct new investment toward diversified funds. I also find suggestive evidence of learning: investors are more likely to use financial concepts in subsequent prompts after generative AI introduces them.

\begingroup
\widowpenalty=10000
\noindent\textbf{Related literature.} First, I contribute to the emerging literature on the economic and financial effects of generative AI. \citet{MoOuyang2025} provide a comprehensive review of this literature. \citet{BrynjolfssonLiRaymond2025} find productivity gains among customer-support workers, especially those with less experience. Related work examines writing tasks \citep{NoyZhang2023} and investors' information processing \citep{BlankespoorCroomGrant2026}. OpenAI and Anthropic studies document what people ask and the tasks for which they use generative AI \citep{ChatterjiEtAl2025,HandaEtAl2025}. \citet{ChoukhmaneEtAl2026} ask a representative sample to write prompts seeking financial advice from LLMs and simulate the effects of following the advice. They find that following this advice would lead to choices more consistent with life-cycle theory, including greater participation in diversified equity funds. \citet{NgangoueSchotterWang2026} find that ChatGPT's advice on major life decisions varies with socioeconomic background. Other work uses LLMs as simulated economic agents \citep{HortonEtAl2023,HaoXie2025,VerstyukDouglas2025}, examines their preferences and biases \citep{RossKimLo2024,BiniEtAl2026,OuyangYunZheng2025,FedykEtAl2026}, and studies how financial advice responds to investor characteristics \citep{RumpfEtAl2026,FiebergEtAl2025,TakayanagiEtAl2025,FoltynOlsson2026}. My contribution is to provide, to my knowledge, the first evidence on the implementation and effects of AI advice.\par
\endgroup

\purpleaddition{Second, I contribute to the literature on financial advice by examining a new form of financial advice. Existing literature focuses on human financial advisors and robo-advice. The motivation behind this literature is that, in theory, financial advice might mitigate \redreview{under-diversification} and other mistakes observed in retail investors. However, in practice, the literature has identified several shortcomings of human advice. First, incentives may distort \redreview{advice} \citep{MullainathanNoethSchoar2012,ChalmersReuter2020}. Further, \citet{BhattacharyaEtAl2012} show that even unbiased and \redreview{beneficial} advice is \redreview{rarely} followed. They \redreview{offer} advice to a sample of German \redreview{households} and show that few households follow the provided advice. Other work examines advisor beliefs and limited tailoring \citep{LinnainmaaMelzerPrevitero2021,ReuterSchoar2024}, including Canadian evidence that clients' portfolios closely reflect their advisers' own asset allocations \citep{FoersterEtAl2017}. The literature on \redreview{robo-advice} finds more promising evidence of its benefits (\citealp{DAcuntoPrabhalaRossi2019,RossiUtkus2024}; see \citealp{DAcuntoRossi2023}, for a review). Generative AI advice differs from automated robo-advice in implementation: individuals must choose which recommendations to follow and execute the trades themselves. Conversational evidence offers an alternative to survey-based methods for studying investors' beliefs and portfolio choices \citep[e.g.,][]{VonGaudecker2015,ChoiRobertson2020,GiglioEtAl2021}. I find that implementation is higher when answers are more personalized, including when they use information from linked accounts. This finding complements evidence that demographic similarity increases adherence to human advice \citep{StolperWalter2019}. I also find suggestive evidence of learning: investors are more likely to use financial concepts in later prompts after generative AI introduces them.}

Finally, I contribute to the literature on household investment mistakes more broadly, and on what forms of treatment can improve financial decisions (see \citealp{Campbell2006} for a review). This literature documents underdiversification \citep{CalvetCampbellSodini2007,VonGaudecker2015}, excessive trading \citep{BarberOdean2000}, and costly fund selection \citep{ChoiLaibsonMadrian2010,BaileyKumarNg2011,BhattacharyaEtAl2017}. \purpleaddition{Explanations for underdiversification, and in particular the combination of single stocks with some weight in \redreview{diversified funds}, include probability weighting \citep{Polkovnichenko2005,DimmockEtAl2021} and incentives to specialize in learning about particular assets \citep{VanNieuwerburghVeldkamp2010}.} Other studies examine financial inertia \citep{MadrianShea2001,AndersenEtAl2020} and the effects of financial education \citep{FernandesLynchNetemeyer2014}. I show that AI advice has the potential to mitigate underdiversification and reduce fund expenses.

The remainder of the paper proceeds as follows. \Cref{sec:setting} describes the platform and linked data. \Cref{sec:advice} documents what investors ask and what the AI recommends. \Cref{sec:strategy} presents the empirical strategy. \Cref{sec:main_results} reports the main results and robustness checks. \Cref{sec:implementation} studies implementation and mechanisms. \Cref{sec:conclusion} concludes.

\section{Setting and Data}\label{sec:setting}

This section describes the data I analyze. I first describe the Mezzi platform and linked financial-account records, and then explain how I construct portfolio and conversation measures.

\subsection{Firm Background}

I use data on U.S. retail investors from Mezzi, a wealth-management platform that launched as a portfolio-tracking application in November 2023. In November 2024, Mezzi introduced a generative AI--based conversational assistant that provides financial advice to its customers. Investors interact with generative AI through a chat interface, submitting prompts about their investments and receiving LLM-generated responses. Generative AI does not execute trades; investors decide whether and how to implement the advice they receive.

Mezzi integrates generative AI with investors' financial-account data through third-party aggregators, covering checking accounts, brokerage accounts, and tax-advantaged accounts such as 401(k)s, Roth/IRA accounts, and 529 accounts. To ensure a complete financial picture of its investors, Mezzi provides onboarding calls and assists investors with connecting brokerage, retirement, and other accounts.

Existing investors and newer sign-ups to the app subsequently adopted generative AI. I define adoption as the date of an investor's first observed prompt.

\subsection{Financial and Conversation Data}

Through third-party aggregators, Mezzi obtains the transaction histories of investors' linked accounts.\footnote{\redreview{Before being made available for this research, the records are stripped of personally identifiable data. All analyses are conducted on these de-identified records, and only aggregate results are reported.}} Transactions and dividend receipts are recorded on a daily basis. For each transaction, I observe the date, security identifier, transaction type, quantity, price, dollar amount, and fee. The records include purchases, sales, transfers, and reinvestments and extend back up to two years before investors first connect their accounts.

Information such as prices and returns comes from CRSP and CRSP Mutual Funds.\footnote{Security identifiers are supplemented using the CRSP--Compustat linking table; historical option prices are from HistoricalOptionData.com.} I match the securities in the account records to the CRSP stock and mutual fund databases. The account data, in conjunction with the CRSP market data, allow me to compute daily portfolio holdings, values, and returns.

I first infer daily holdings from transactions, transfers, reinvestments, and dividend receipts. When a position predates the available transaction history, I recover the number of units held by dividing the cash dividend or fund distribution recorded in the account by the corresponding CRSP distribution per share. Purchases, sales, reinvestments, and split adjustments are then used to update these holdings. I value each position at the daily closing price and aggregate holdings across linked accounts.

In addition to transaction and dividend data, Mezzi periodically obtains snapshots of holdings data, which are used to validate the thus-constructed portfolios. The constructed daily portfolio snapshots contain market values, asset-class composition, concentration measures, and returns.

\purpleaddition{The observed portfolio combines the accounts linked to Mezzi. Assets in unlinked accounts are outside these records, so the portfolio weights describe the investor's connected accounts.}

I measure purchase shares relative to total purchase dollars, and the passive-fund holdings share relative to month-end equity holdings. Appendix~\ref{app:definitions} provides the detailed variable definitions.

The classified conversational sample contains 69,598 initial and follow-up prompts and their corresponding AI answers, with a median of 12 prompts per investor.

\subsection{Summary Statistics}

\Cref{tab:summary_statistics} provides the key summary statistics for the main sample. Panel A reports sample size and demographic characteristics, and Panel B reports portfolio characteristics. For comparison, the table also reports the corresponding statistics for SCF respondents with equity holdings in the 2022 Survey of Consumer Finances. {\begingroup\leavevmode\pdfcolorstack 0 push{0 g 0 G}\Cref{tab:turnover_comparison} compares monthly turnover of Mezzi investors with that in \citet{GiglioEtAl2021} and \citet{BarberOdean2000}. An important distinction of the Mezzi data is that they track investments across accounts at different institutions, while \citet{GiglioEtAl2021} and \citet{BarberOdean2000} use accounts at Vanguard and one discount brokerage, respectively. When I restrict the Mezzi data to each investor's largest account to make the estimates more comparable, Mezzi users have higher mean monthly turnover than Vanguard investors (7.50 versus 2.30 percent), but turnover comparable in magnitude to the purchase turnover reported by Barber and Odean (7.50 versus 6.49 percent).\pdfcolorstack 0 pop\endgroup}

Most Mezzi equity owners combine indirectly held equity with substantial investments in individual stocks. Among direct-stock owners, the median investor holds 13 stocks and allocates 41.0 percent of total equity to direct stocks. The median total-equity, indirect-equity, and direct-equity shares of the observed portfolio are 75.3 percent, 43.4 percent, and 25.3 percent, respectively. Applying the same definitions to the 2022 Survey of Consumer Finances yields corresponding medians of 35.9 percent for the direct fraction of equity, four directly held stocks, and portfolio shares of 44.0 percent, 37.8 percent, and 10.9 percent.

\Needspace{9\baselineskip}Mezzi investors lean wealthier than equity-owning SCF households (median observed portfolio value of approximately \$556,000 versus \$155,000) and are more active investors (75.0 percent versus 28.2 percent hold more than one individual stock). However, these characteristics are consistent with survey evidence on who uses GenAI for financial information. An HSBC--Ipsos survey finds that 82 percent of high-net-worth investors with at least \$2 million in investable assets use AI for finance and investment tasks, compared with 73 percent across its full sample of affluent and high-net-worth investors. Only 9 percent of high-net-worth respondents report that AI has not meaningfully changed how they manage their wealth, compared with 26 percent of investors with \$100,000--\$250,000 in investable assets \citep{HSBC2026}. \citet{BlankespoorCroomGrant2026} similarly find that more sophisticated retail investors lead adoption. Thus, while the Mezzi sample is not representative of the overall SCF population, its characteristics are consistent with those of the retail investors most likely to use GenAI for investment decisions.

\newcommand{\appendixTurnoverComparisonTable}{%
\begin{table}[!htbp]
\centering
\begingroup
\pdfcolorstack 0 push{0 g 0 G}
\singlespacing
\small
\caption{Monthly portfolio turnover}
\label{tab:turnover_comparison}
\setlength{\tabcolsep}{5pt}
\renewcommand{\arraystretch}{1.15}
\begin{tabularx}{\textwidth}{@{}Xlrr@{}}
\toprule
Sample & Account coverage & Mean (\%) & Median (\%) \\
\midrule
Mezzi & All linked accounts & 8.39 & 2.09 \\
Mezzi & Largest account only & 7.50 & 1.55 \\
Barber--Odean (2000) & One brokerage & 6.49 & 2.67 \\
Giglio et al.\ (2021) & Vanguard only & 2.30 & 0.91 \\
\bottomrule
\end{tabularx}
\pdfcolorstack 0 pop
\endgroup
\end{table}
}

\newcommand{\appendixSummaryStatisticsTable}{%
\begin{table}[!htbp]
\centering
\begin{threeparttable}
\caption{Summary statistics: Mezzi and the 2022 Survey of Consumer Finances}
\label{tab:summary_statistics}
\small
\setlength{\tabcolsep}{3pt}
\renewcommand{\arraystretch}{0.96}
\begin{tabular*}{\textwidth}{@{\extracolsep{\fill}}lrrrrrr@{}}
\toprule
& \multicolumn{3}{c}{Mezzi} & \multicolumn{3}{c}{2022 SCF} \\
\cmidrule(lr){2-4}\cmidrule(lr){5-7}
Variable & Mean & SD & Median & Mean & SD & Median \\
\midrule
\multicolumn{7}{@{}l}{\textit{Panel A. Sample and Demographic Characteristics}} \\
\hspace{1em}Equity-owning sample, $N$ & 1,854 & -- & -- & 2,966 & -- & -- \\
\hspace{1em}Age (years) & 52.9 & 12.9 & 55.0 & 52.1 & 16.8 & 52.0 \\
\hspace{1em}Married (\%) & 79.6 & & & 67.3 & & \\
\hspace{1em}Any children/dependents (\%) & 54.0 & & & 39.7 & & \\
\hspace{1em}Number of children/dependents & 0.91 & 0.99 & 1.00 & 0.71 & 1.05 & 0.00 \\
\addlinespace[3pt]
\multicolumn{7}{@{}l}{\textit{Panel B. Portfolio Characteristics}} \\
\hspace{1em}Hold $>1$ direct stock (\%) & 75.0 & & & 28.2 & & \\
\hspace{1em}Portfolio value (\$000) & 1,908.9 & 2,925.8 & 555.7 & 845.3 & 5,986.9 & 155.0 \\
\hspace{1em}Retirement share of investable wealth (\%) & 33.9 & 36.4 & 19.3 & 71.6 & 37.3 & 96.8 \\
\addlinespace[2pt]
\multicolumn{7}{@{}l}{\hspace{1em}\textit{Portfolio composition}} \\
\hspace{2em}Direct share of total equity (\%) & 44.9 & 32.6 & 41.0 & 45.4 & 38.5 & 35.9 \\
\hspace{2em}Number of direct stocks & 39.3 & 62.7 & 13.0 & 10.4 & 20.0 & 4.0 \\
\hspace{2em}Total-equity share of portfolio (\%) & 70.4 & 23.4 & 75.3 & 46.1 & 29.3 & 44.0 \\
\hspace{2em}Indirect-equity share of portfolio (\%) & 42.5 & 25.5 & 43.4 & 41.7 & 28.2 & 37.8 \\
\hspace{2em}Direct-equity share of portfolio (\%) & 33.6 & 29.4 & 25.3 & 20.8 & 24.1 & 10.9 \\
\bottomrule
\end{tabular*}
\begin{tablenotes}[flushleft]\footnotesize
\item \textit{Notes:} {\color{black} This table reports summary statistics for \redreview{Mezzi investors and equity holders in the 2022 Survey of Consumer Finances (SCF)}. The \redreview{SCF} sample consists of \redreview{2,966 distinct equity-owning observations; the five implicates are not separate observations}. For \redreview{Mezzi}, the statistics are computed using \redreview{each investor's latest positive connected portfolio}. For \redreview{binary measures}, the Mean column reports \redreview{the percentage satisfying the condition}; \redreview{SD and Median are left blank}. The portfolio measures are defined following \redreview{\citet{Polkovnichenko2005}}. The sample is restricted to \redreview{direct-stock owners} for \redreview{direct-share and stock-count statistics}, and to \redreview{holders of the corresponding equity type} for \redreview{portfolio shares}. I measure \redreview{SCF shares} relative to \redreview{financial assets as defined in that paper}, and \redreview{Mezzi shares} relative to \redreview{observed connected portfolio value}. \redreview{Indirect equity} includes \redreview{funds, retirement accounts, annuities, trusts, and managed accounts}. \redreview{Retirement share} is the ratio of \redreview{retirement-account wealth} to \redreview{investable wealth}.}
\end{tablenotes}
\end{threeparttable}
\end{table}
}

\newcommand{\appendixInvestorComparisonTable}{%
\begin{table}[!htbp]
\centering
\color{proposedpurple}
\caption{Investor Buy Intent and Gen AI Buy Advice}
\label{tab:prompt_recommendation_tickers}
\begin{threeparttable}
\small
Share of messages (\%)\par\vspace{5pt}
\renewcommand{\arraystretch}{1.12}
\begin{tabularx}{\textwidth}{@{}>{\color{proposedpurple}\raggedright\arraybackslash}X>{\color{proposedpurple}\centering\arraybackslash}p{1.25in}>{\color{proposedpurple}\centering\arraybackslash}p{1.25in}@{}}
\toprule
& Investors' prompts & Gen AI answers \\
& (buy intent) & (buy advice) \\
\midrule
Stocks & 1.9 & 4.6 \\
\quad With an individual-stock ticker & 1.9 & 4.4 \\
\addlinespace[7pt]
ETFs/funds & 3.5 & 18.0 \\
\quad With an ETF/fund ticker & 1.7 & 15.7 \\
\bottomrule
\end{tabularx}
\begin{tablenotes}[flushleft]\footnotesize
\item \textit{Notes:} {\color{black} This table compares \redreview{investors' prompts and the corresponding generative AI answers}. The measures are \redreview{interest in buying} for \redreview{prompts} and \redreview{buy recommendations} for \redreview{answers}. I exclude \redreview{tickers mentioned only as existing holdings} and assign equal weight to \redreview{each investor}.}
\end{tablenotes}
\end{threeparttable}
\end{table}
}

\begingroup
\color{proposedpurple}
\section{The Content of Generative AI Financial Advice}\label{sec:advice}
This section examines the content of investors' prompts and the investment advice they receive from generative AI. \Cref{fig:prompt_answer_wordclouds} shows word clouds for investors' prompts and generative AI responses as a high-level overview of the topics discussed. \citet{ChoukhmaneEtAl2026} provide a comprehensive comparison of the topics and financial products discussed in survey respondents' prompts and the corresponding LLM advice. I focus on ticker-level advice to inform the staggered-adoption design based on how advice differs from investor intentions revealed in prompts. First, I compare the securities mentioned in investors' prompts with those recommended in gen AI answers. Second, I examine how generative AI buy and sell recommendations differ.

I identify stock and fund terms and explicit ticker symbols in the text. I use an LLM to identify buy and sell recommendations in gen AI answers. In addition, I categorize prompts as either open-ended or expressing a specific investment idea. This allows me to examine what generative AI recommends when investors have not proposed a specific investment idea.

The most pronounced difference between AI-recommended tickers and those investors express interest in is the greater emphasis on ETFs and funds in AI recommendations. Table~\ref{tab:prompt_recommendation_tickers} compares buy interest in investors' prompts with buy recommendations in gen AI answers. A message using both words and tickers of the same type counts once. Each column averages messages within investors and then gives each investor equal weight. Context-only ticker mentions in answers are excluded. Answers without recommendations remain in the denominator.

For the average investor, stocks are considered for purchase in 1.9 percent of prompts and recommended in 4.6 percent of gen AI answers. ETFs and funds are considered for purchase in 3.5 percent of prompts and recommended in 18.0 percent of answers. The prevalence of ETF and fund buy recommendations implies that gen AI adoption could shift subsequent investment toward funds.

Another feature of gen AI advice is that buy recommendations predominantly concern ETFs and funds, while sell recommendations are more evenly divided between funds and individual stocks. Panel~A of Table~\ref{tab:recommendation_matrix} reports the composition of ticker-level recommendations. For this table, open prompts are classified by the LLM as having no implied desired investment action---that is, they do not ask about a specific investment idea. Among buy recommendations responding to open-ended \redreview{prompts, 89.7 percent concern an ETF or mutual fund and 10.3 percent concern an individual stock. Across all prompts, the corresponding shares are 85.0 and 15.0 percent. Panel A gives each ticker-level buy or sell recommendation equal weight. Appendix Table~\ref{tab:prompt_recommendation_tickers} includes answers without buy recommendations and gives each investor equal weight. The fund tilt is therefore present even when the investor has not proposed a specific investment idea. Sell recommendations are nearly balanced between funds and individual stocks, with funds accounting for 49.6 percent.} 

Panel B measures how widely each type of advice is received. Within each category, a recipient is counted once regardless of how often that advice is repeated. Overall, 96.9 percent of investors in my sample who receive buy advice receive at least one ETF or fund buy recommendation, compared with 48.0 percent for individual stocks (Panel~B of Table~\ref{tab:recommendation_matrix}).

\begin{table}[!htbp]
\centering
\color{proposedpurple}
\caption{Composition of ticker-level recommendations}
\label{tab:recommendation_matrix}
\begin{threeparttable}
\footnotesize
\renewcommand{\arraystretch}{1.02}
\begin{tabular*}{0.90\textwidth}{@{\extracolsep{\fill}}lccc@{}}
\toprule
& \multicolumn{1}{c}{ETF/fund (\%)} & \multicolumn{1}{c}{Individual stock (\%)} & \multicolumn{1}{c}{Difference (pp)} \\
\midrule
\multicolumn{4}{l}{\textit{Panel A. Share of recommendations}} \\
Open prompts: buy & 89.7 & 10.3 & 79.3\sym{***} \\
Open prompts: sell & 52.6 & 47.4 & 5.2 \\
All prompts: buy & 85.0 & 15.0 & 70.0\sym{***} \\
All prompts: sell & 49.6 & 50.4 & -0.9 \\
\addlinespace
\multicolumn{4}{l}{\textit{Panel B. Share of investors receiving at least one recommendation of each type}} \\
Buy recipients & 96.9 & 48.0 & 48.9\sym{***} \\
Sell recipients & 70.0 & 80.7 & -10.7\sym{***} \\
\bottomrule
\end{tabular*}
\begin{tablenotes}[flushleft]\footnotesize
\item \textit{Notes:} {\color{black} Panel A reports \redreview{the security-type composition of exact ticker-level recommendations}. Open prompts are classified by the LLM as having no implied desired investment action. Panel B reports \redreview{the share of individuals receiving at least one recommendation of each type}. \redreview{An individual may receive both types, so recipient shares need not sum to 100.} Difference is defined as \redreview{the ETF/fund share minus the individual-stock share, calculated before rounding}. The tests compare \redreview{the two shares}, using \redreview{investor-clustered standard errors in Panel A and paired investor-level $t$-tests in Panel B}. \redreview{All tests are two-sided.} Significance levels: $^{*}p<0.10$, $^{**}p<0.05$, $^{***}p<0.01$.}
\end{tablenotes}
\end{threeparttable}
\end{table}
\enlargethispage{\baselineskip}
In a more general classification that also captures advice without a ticker, 10.1 percent of classified answers recommend adding to broad/index funds or diversified baskets. Conditional on a ticker being mentioned in the answer, this share is 14.2 percent.

\FloatBarrier
\endgroup

\section{Empirical Strategy}\label{sec:strategy}

I identify the effect of AI financial advice using two complementary difference-in-differences designs. The first exploits staggered variation in when users begin interacting with the AI assistant. Users begin using the assistant between November 2024 and July 2026, and I observe up to two years of historical account data, enabling me to compare their investment behavior before and after adoption.

The second exploits two platform-side changes in the system prompt that made the advice more explicit and actionable, in the sense that the share of advice recommending tickers first increases and then decreases dramatically.

The two designs are complementary in that they have different strengths and face different threats to identification. The staggered-adoption design draws on adoption events distributed across users and calendar dates, but users endogenously choose whether and when to adopt. The platform-change design holds users' prior selection into AI use fixed, but is more exposed to contemporaneous developments because the system prompt changed on common calendar dates.

The results are consistent across the two estimation strategies. Both show that AI financial advice shifts investment away from individual stocks and toward diversified, passive, low-cost funds. The magnitudes also line up quantitatively across the two designs. Scaling the estimates by the corresponding increase in exposure to diversified-fund recommendations, both designs imply a similar increase in fund investment per additional fund/ETF recommendation.

\subsection{Staggered Adoption}\label{sec:staggered_adoption}

First, I use a staggered-adoption design exploiting the fact that the data provide historical transactions and portfolio details up to two years prior to a user signing up for Mezzi and starting to use the AI financial assistant.

Following the literature, I use the interaction-weighted estimator of \citet{SunAbraham2021} to avoid the ``forbidden comparison'' problem that two-way fixed-effects estimators suffer from in staggered-adoption designs.

For individual outcomes, I exploit variation in the month of first use. The analysis retains individuals with a common October 2024 portfolio baseline; individuals with no observed AI prompt form the comparison group. For individual $i$ in calendar month $t$, I estimate cohort-specific event-time effects around first use:

\begin{equation}
y_{it}=\alpha_i+\delta_t+\sum_{g}\sum_{k\neq -1}\beta_{gk}
\mathbf{1}\{\mathrm{AI}_i=g\}\mathbf{1}\{t-g=k\}+\varepsilon_{it},
\label{eq:sunab}
\end{equation}

\noindent where $\mathrm{AI}_i$ is the first-adoption month and month $-1$ is omitted. I aggregate the cohort-specific coefficients using the interaction-weighted estimator of \citet{SunAbraham2021} and report their average over event months 1 through 9. Observations are individual-months, and standard errors are clustered by individual and calendar month.

The main concern with this design is selection into treatment. AI usage is clearly not randomly assigned, and the timing of AI adoption as well as the questions asked of the AI financial assistant are endogenously chosen by users. Given this concern, I focus on an outcome variable that is consistently targeted by AI advice and is stable across time and variation in user questions and characteristics. The strongest time- and query-invariant feature of AI-generated advice is its tendency to recommend diversified funds rather than individual stocks. In my data, 89.7 percent of AI buy recommendations are for an ETF or mutual fund, compared with 10.3 percent for an individual stock. At the user level, 96.9 percent of users receiving buy advice receive at least one ETF or fund recommendation. This preference is also externally validated by \citet{ChoukhmaneEtAl2026}, who use investment questions written by a representative survey sample, feed these questions to LLMs, and find that the advice would move respondents toward higher participation in diversified equity funds.

Individual fixed effects absorb persistent differences across investors, and calendar-month fixed effects absorb shocks shared by the sample. The specification therefore compares within-individual changes around first use with common calendar-time movements.

My primary outcome is the share of purchase dollars allocated to passive index funds. I also examine the passive-index share of month-end equity holdings, net investment between funds and individual stocks, the idiosyncratic risk of purchased securities, and the fees of purchased funds.

\subsection{Platform-Side Change in Recommendation Actionability}\label{sec:platform_design}

Second, I complement this design with a second DID study using a platform-side change in how advice is supplied.

Figure~\ref{fig:platform_did} plots the shift in actionability, the raw ETF/fund purchase measures, and the differences between the two exposure groups. The share of advice containing explicit ticker buy recommendations increases from a weekly average of 18.0 percent before the change to 33.4 percent during the high-actionability period beginning in the calendar week of December 15, 2025, and then declines to 5.6 percent during the low-actionability period beginning in the calendar week of January 12, 2026.

This shift in treatment happens in a relatively short window of less than four weeks. To ensure a reasonable probability of receiving advice in the different treatment windows, I sort users on pre-September 2025 AI usage. The idea is that, given some degree of persistence in how much investors seek AI advice, the group with higher exposure has the best chance of receiving advice under the different regimes.

\purpleaddition{Thus, this avoids the endogenous treatment-timing selection problem of the staggered DID (Section~\ref{sec:staggered_adoption}). The identification assumptions are that only AI users are affected by the platform-side shift in advice and that, absent this shift, high-exposure users and permanent non-users would have followed parallel trends in investment outcomes. \redreview{For gross purchase} share, \redreview{the staggered-DID estimates show} a shift in purchases rather than \redreview{an} upward trend, thus \redreview{supporting} parallel trends \redreview{after the initial response to adoption (Figure~\ref{fig:allocation-event-study}, Panel A)}. The \redreview{ongoing} treatment effect of using AI for financial advice must not generate differential trends over this period \citep{deChaisemartinDHaultfoeuille2026}.}

My main regression specification for this design is a simple DID. The weekly outcome is the ETF and fund share of gross purchase dollars. The regression includes individual and calendar-week fixed effects:

\begin{equation}
y_{iw}=\alpha_i+\delta_w+\beta_H(\text{AI}_i\times\text{High}_w)
+\beta_L(\text{AI}_i\times\text{Low}_w)+u_{iw}.
\label{eq:platform}
\end{equation}

\purpleaddition{The coefficient $\beta_H$ measures the change in the purchase-share gap between high-exposure investors and non-users from the pre-period to the high-actionability period. The change in that gap when actionability subsequently falls is $\beta_L-\beta_H$.}

The pre-period is omitted. I report the highest-quartile differential during the high-actionability period and its change when actionability falls. Standard errors are clustered by individual and calendar week. Table~\ref{tab:platform_did} reports the estimates, and Figure~\ref{fig:platform_event_studies} reports the corresponding event studies.

\Needspace{0.99\textheight}
\section{Main Results}\label{sec:main_results}

\subsection{Main Outcomes}

\begin{figure}[H]
\singlespacing
\centering
\includegraphics[width=\paperfigwidth]{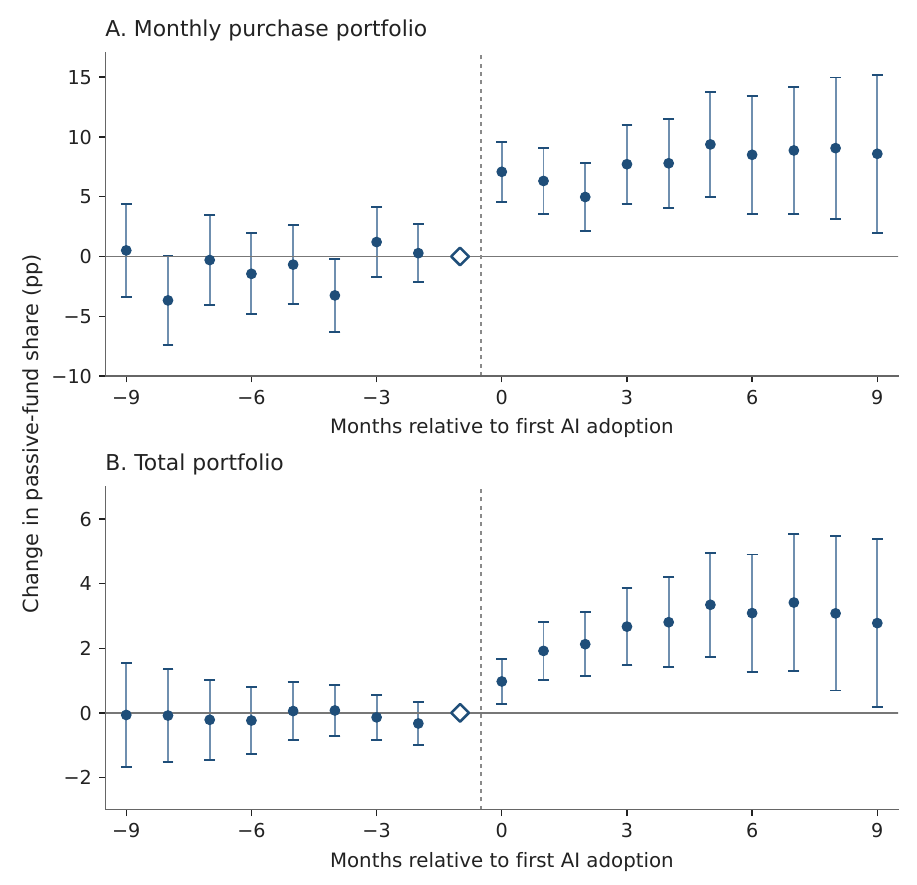}
\caption{Passive-fund shares after AI adoption}
\label{fig:allocation-event-study}
\begin{minipage}{0.93\textwidth}
\footnotesize\textit{Notes:} {\color{black} This figure plots the estimated coefficients and \redreview{95 percent} confidence intervals from \redreview{Sun--Abraham} event-study regressions. The dependent variable is \redreview{the direct-index fund share of the monthly purchase portfolio} in Panel A and \redreview{the direct-index share of month-end equity holdings} in Panel B. Event time is measured relative to \redreview{AI adoption}, and \redreview{month $-1$} is omitted. Standard errors are double-clustered by \redreview{individual and calendar month}.}
\end{minipage}
\end{figure}

Figure~\ref{fig:allocation-event-study} shows the Sun--Abraham event-study estimates for the impact of AI financial advice on the monthly purchase share and the month-end portfolio share. I find an immediate 7.08-percentage-point jump in the purchase share in the adoption month. The portfolio change is more gradual as purchases accumulate. The shift in the net passive-fund share is less pronounced, consistent with sale decisions also being driven by tax and rebalancing considerations.

Table~\ref{tab:main-outcomes} shows the impact of AI adoption on investment behavior. Column (1) reports that, controlling for calendar-month and individual fixed effects, obtaining AI financial advice increases the share of monthly investments going to direct-index funds by 7.60 percentage points, or 22.8 percent relative to the dependent-variable mean of 33.30 percent.

Column (2) reports the estimated impact on the net passive-fund share, defined as fund purchases plus individual-stock sales minus fund sales and individual-stock purchases, scaled by gross noncash trading. The net passive-fund share increases by 4.03 percentage points. Column (3) reports the effect on direct-stock purchases: the individual-stock share falls by 5.88 percentage points. Finally, columns (4) and (5) report the impacts on month-end equity holdings: the direct-index fund share increases by 2.73 percentage points, and the individual-stock share falls by 2.53 percentage points.

\begingroup
\let\mainoutcomestable\table
\renewcommand{\table}[1][]{\mainoutcomestable[!htbp]\onehalfspacing}
\begin{table}[H]
\centering
\caption{Effects of AI adoption on investment allocation}
\label{tab:main-outcomes}
\begin{threeparttable}
\small
\setlength{\tabcolsep}{3pt}
\begin{tabular}{lccccc}
\toprule
& \multicolumn{3}{c}{Monthly purchase portfolio} & \multicolumn{2}{c}{\makecell{Month-end portfolio\\holdings}} \\
\cmidrule(lr){2-4}\cmidrule(l){5-6}
& \makecell{Passive-fund\\share} & \makecell{Net passive-fund\\share} & \makecell{Individual-stock\\share} & \makecell{Passive-fund\\share} & \makecell{Individual-stock\\share} \\
& (1) & (2) & (3) & (4) & (5) \\
\midrule
Post-adoption effect & 7.60\sym{***} & 4.03\sym{**} & $-5.88$\sym{***} & 2.73\sym{***} & $-2.53$\sym{***} \\
& (1.55) & (1.95) & (1.71) & (0.68) & (0.71) \\
\midrule
DV mean & 33.30 & 14.39 & 46.81 & 38.39 & 49.69 \\
$R^{2}$ & 0.61 & 0.36 & 0.63 & 0.90 & 0.91 \\
Individual fixed effects & Yes & Yes & Yes & Yes & Yes \\
Calendar-month fixed effects & Yes & Yes & Yes & Yes & Yes \\
\bottomrule
\end{tabular}
\begin{tablenotes}[flushleft]\footnotesize
\item \textit{Notes:} {\color{black} This table reports estimates from panel regressions of \redreview{investment allocation} on \redreview{AI adoption}. The unit of observation is \redreview{an individual-month}. The dependent variables in columns \redreview{(1)--(5)} are \redreview{the direct-index fund share of purchases, the selling-inclusive net passive-fund share, the individual-stock share of purchases, the direct-index share of month-end equity holdings, and the individual-stock share of month-end equity holdings}, respectively. Column \redreview{(1)} restricts the sample to \redreview{months with purchases of at least 0.5 percent of the opening portfolio}. \redreview{No-trade months are missing in column (2).} All columns report \redreview{Sun--Abraham} estimates. Standard errors are double-clustered by \redreview{individual and calendar month} and reported in parentheses. Significance levels: $^{*}p<0.10$, $^{**}p<0.05$, $^{***}p<0.01$.}
\end{tablenotes}
\end{threeparttable}
\end{table}

\endgroup

The increase in fund allocations leads to a complementary decrease in idiosyncratic volatility. This matters because AI adoption could increase the diversified part of the purchase portfolio while also increasing purchases of volatile individual stocks.

Table~\ref{tab:purchase-characteristics} reports additional outcomes related to the characteristics of purchases. Columns (1)--(3) report different measures of idiosyncratic volatility. Shifting from individual stocks to diversified funds lowers idiosyncratic volatility: it falls by 13.6 percent using a U.S. market benchmark, 11.0 percent using the MSCI World Index, and 11.5 percent using Welch's BSWA estimator. Column (4) reports the average volatility of stock-only purchases and shows no statistically significant change. Column (5) reports the expense ratio of funds purchased, which decreases by 3.57 basis points. Following \href{https://doi.org/10.1086/524204}{Calvet, Campbell, and Sodini (2007)}, I also report the return loss of the combined monthly purchase portfolio. It falls by 39.9 percent.

\pinkaddition{Figure~\ref{fig:pre_post_volatility} shows the distributions of purchase-portfolio idiosyncratic volatility, total volatility, the passive-fund share of purchases, and fund expense ratios before and after AI adoption.} \pinkaddition{Figure~\ref{fig:idiosyncratic_volatility_fe} reports the stacked-DID event-study estimates for the idiosyncratic volatility of purchases.}

\pinkaddition{Conditional on purchasing individual stocks, I find no statistically significant change in their concentration, \redreview{total volatility, or idiosyncratic volatility (Table~\ref{tab:stock-purchase-offset}).}} \redreview{The estimated effects on fund expense ratios remain negative across alternative estimators and when all fee-covered fund purchases are included, although precision varies across specifications (Table~\ref{tab:fee_robustness}).}

{\color{black} These results show \redreview{a decline in the idiosyncratic volatility of new purchases following AI adoption}, consistent with \redreview{the increase in fund investment}. I find no evidence of \redreview{an offsetting increase in the risk of individual-stock purchases}.}

\begin{figure}[H]
\centering
\includegraphics[width=\textwidth]{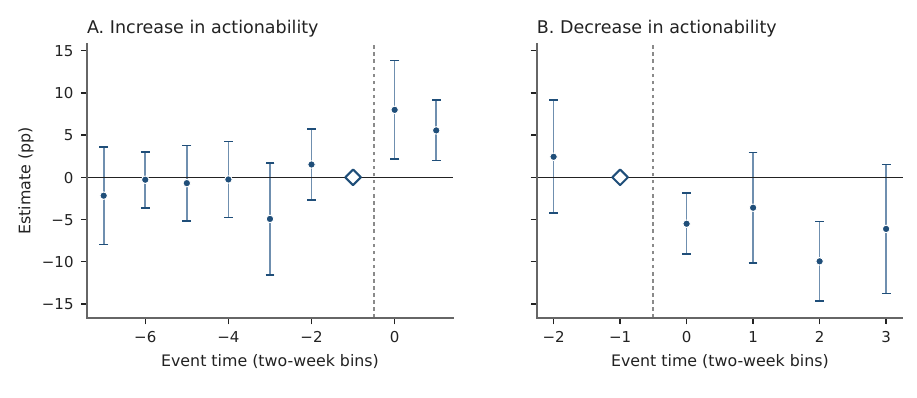}
\caption{ETF/fund purchase shares around changes in recommendation actionability}
\label{fig:platform_event_studies}
\begin{minipage}{\paperfigwidth}
\footnotesize\textit{Notes:} {\color{black} This figure plots the estimated coefficients and \redreview{95 percent} confidence intervals from event-study regressions around \redreview{the increase and decrease in recommendation actionability}. The dependent variable is \redreview{the ETF/fund share of gross noncash purchase dollars}. Event time is measured in \redreview{bins of two complete calendar weeks}, with \redreview{bin $-1$} omitted. All regressions include \redreview{individual and calendar-week} fixed effects. Standard errors are double-clustered by \redreview{individual and calendar week}.}
\end{minipage}
\end{figure}

{\color{black} Figure~\redreview{\ref{fig:platform_event_studies}} and Table~\redreview{\ref{tab:platform_did}} report the results for \redreview{changes in recommendation actionability}. An increase in \redreview{actionability} is associated with an \redreview{8.13}-percentage-point increase in \redreview{the ETF/fund share of gross purchases for high-exposure investors relative to permanent non-users}. In contrast, \redreview{this share} falls by \redreview{7.67 percentage points} when \redreview{actionability decreases}. \redreview{The outcome includes all ETFs and funds, a broader category than the direct-index outcome in Table~\ref{tab:main-outcomes}.}}

\subsection{Heterogeneity by Portfolio Characteristics}

\purpleaddition{The robo-advice literature shows that investors with less diversified portfolios tend to benefit more from advice \citep*{DAcuntoPrabhalaRossi2019,RossiUtkus2024}. I explore two dimensions in which this may apply \redreview{to} generative AI advice. First, I sort individuals into \redreview{quintiles of pre-AI} fund \redreview{shares}. Table~\ref{tab:heterogeneity} shows how the effect \redreview{varies across} quintiles. I find that the \redreview{estimated} effect of \redreview{generative} AI advice adoption \redreview{on the fund share of purchases is strongest} for the bottom two \redreview{quintiles}. This \redreview{result} is consistent with the idea that \redreview{individuals with lower initial fund shares have more scope to benefit from advice that encourages diversification.}}

{\color{black} Table~\redreview{\ref{tab:diversification_heterogeneity}} reports the corresponding results using \redreview{Sun--Abraham and stacked-DID specifications}. The \redreview{stacked-DID} test does not reject the null hypothesis that \redreview{the effects are equal across quintiles}.}

\begin{table}[H]
\centering
\caption{Heterogeneity by pre-AI diversification}
\label{tab:heterogeneity}
\begin{threeparttable}
\small
\setlength{\tabcolsep}{11pt}
\begin{tabular}{lccccc}
\toprule
& Q1 & Q2 & Q3 & Q4 & Q5 \\
\midrule
\multicolumn{6}{l}{\textit{Passive-index-fund purchase share}} \\
Post-adoption effect & 7.45\sym{***} & 14.35\sym{***} & 6.82\sym{***} & 3.99 & 1.04 \\
& (1.81) & (2.53) & (2.49) & (2.68) & (1.98) \\
\bottomrule
\end{tabular}
\begin{tablenotes}[flushleft]\footnotesize
\item \textit{Notes:} {\color{black} This table reports \redreview{Sun--Abraham} estimates separately by \redreview{pre-AI diversified-fund portfolio-share quintile}. Individuals are assigned to groups using \redreview{this share}, with \redreview{assignments fixed once}. The dependent variable is \redreview{the direct-index fund share of the monthly purchase portfolio}, measured in \redreview{percentage points}. Standard errors are double-clustered by \redreview{individual and calendar month} and reported in parentheses. Significance levels: $^{*}p<0.10$, $^{**}p<0.05$, $^{***}p<0.01$.}
\end{tablenotes}
\end{threeparttable}
\end{table}

\begin{figure}[!htbp]
\centering
\includegraphics[width=0.64\textwidth]{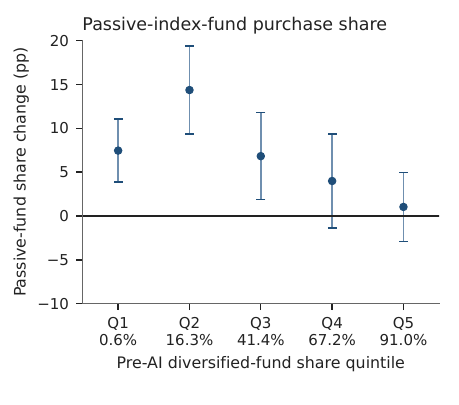}
\caption{Effects by pre-AI diversified-fund share}
\label{fig:heterogeneity}
\begin{minipage}{0.93\textwidth}
\footnotesize\textit{Notes:} {\color{black} This figure reports \redreview{Sun--Abraham} estimates separately by \redreview{pre-AI diversified-fund portfolio-share quintile}. Individuals are grouped according to \redreview{this share}, with \redreview{quintile assignments fixed once}. The dependent variable is \redreview{the direct-index fund share of the monthly purchase portfolio}, measured in \redreview{percentage points}. Each point is an estimated coefficient; the error bars indicate \redreview{95 percent} confidence intervals. Standard errors are double-clustered by \redreview{individual and calendar month}.}
\end{minipage}
\end{figure}

\FloatBarrier

\subsection{Robustness}\label{sec:robustness_main}

In this subsection, I conduct a number of robustness tests of the main results.

First, I show that my main result is robust to using different staggered difference-in-differences estimators. Table~\ref{tab:robustness-estimators} and Figure~\ref{fig:robustness-estimators} show the main estimates using Sun--Abraham, stacked DID, Callaway--Sant'Anna, Borusyak--Jaravel--Spiess, de Chaisemartin--D'Haultfoeuille, and traditional two-way fixed effects. The coefficients for the monthly purchase portfolio remain economically and statistically significant and of similar magnitude. The net passive-fund share estimates are also positive and statistically significant in three of the four available specifications. The estimates for the month-end portfolio share remain positive but are smaller and less precisely estimated.

Second, I examine a simple event study to observe the raw mean changes in the key variable following AI adoption. As with the staggered design, Figure~\ref{fig:robustness-raw} shows no systematic pre-adoption trend and a clear increase in the fund share following adoption. Because the figure includes adopters only and does not adjust for calendar time or a comparison group, it is descriptive rather than a raw representation of the staggered difference-in-differences estimator.

Third, I examine robustness to different passive-fund definitions. Table~\ref{tab:robustness-fund-definitions} reports estimates using the direct-index and CRSP B/D/E index-fund definitions. The estimates for both the monthly purchase portfolio and the month-end portfolio remain positive and similar under the narrow and broad definitions.

\begingroup\color{reviewdarkred}
\begin{samepage}
\textcolor{proposedpurple}{Fourth, I examine an alternative to the staggered DID estimation.} \citet{CarlinOlafssonPagel2023} use the release of a mobile financial application in intention-to-treat and DID specifications to study how easier access to financial information affects consumer financial decisions. \textcolor{proposedpurple}{I replicate this approach by} using \textcolor{proposedpurple}{the November 2024 introduction of the AI assistant on Mezzi} as the common \textcolor{proposedpurple}{start-of-treatment} date. I compare changes in fund purchase shares between investors who begin using AI within nine months of launch \textcolor{proposedpurple}{and investors who do not.} \textcolor{proposedpurple}{The plot} in Appendix Figure~\ref{fig:robustness-launch} \textcolor{proposedpurple}{indicates parallel trends before users start adopting AI, followed by an} increase in fund purchase shares among AI users relative to non-users.
\textcolor{proposedpurple}{Panel A plots cumulative AI adoption. Panel B plots the weekly fund purchase shares for the two groups,} and Panel C plots the difference between them. \textcolor{proposedpurple}{Panel D reports the DID estimates.} Following the rollout, fund purchase shares increase by 7.89 percentage points among AI users relative to non-users.
\par\end{samepage}\endgroup

Fifth, I examine robustness to the minimum activity required in a month. Table~\ref{tab:robustness-activity} reports estimates using every positive purchase month and purchase requirements of 0.1 and 0.5 percent of the opening portfolio. The estimated increase in the passive-fund purchase share remains positive and statistically significant under each requirement.

Finally, I show that the average treatment effect is not skewed by a single adoption cohort. Table~\ref{tab:robustness-cohorts} and Figure~\ref{fig:robustness-cohorts} report treatment effects for early, middle, and late adopters under two cohort definitions. \purpleaddition{The first defines cohorts by dividing the months since November 2024 when the AI assistant was introduced into equal periods. This keeps the duration of the adoption windows fixed but allows the number of adopters to vary. The second defines cohorts by dividing into groups of approximatley equal numbers of adopters. This balances cohort size but allows the calendar span to vary.} Although later cohorts exhibit somewhat larger point estimates, the estimates are positive across both groupings, and the equality tests do not reject the hypothesis that the three cohort effects are the same.

\FloatBarrier

\section{Implementation and Mechanisms}\label{sec:implementation}

This section investigates the mechanisms that lead to the shift toward funds following generative AI adoption. \citet{BhattacharyaEtAl2012} show that even unbiased, high-quality advice is not necessarily implemented. I show direct evidence of advice implementation, with shifts toward funds consistent with the staggered-adoption findings. I therefore investigate which mechanisms and features of generative AI advice may help overcome the low implementation documented for other forms of financial advice.

Section~\ref{sec:implementation_accumulation} documents high rates of advice implementation. Section~\ref{sec:personalization} examines how advice personalization relates to implementation and finds that implementation is higher when answers are more personalized. These findings suggest that personalized advice may help investors recognize concentration risk in their existing holdings and direct new investment toward diversified funds. Finally, Section~\ref{sec:learning} provides suggestive evidence of learning: investors are more likely to use financial concepts in subsequent prompts after generative AI introduces them.

\subsection{Implementation and Portfolio Accumulation}\label{sec:implementation_accumulation}

My main results in Section~\ref{sec:main_results} show that, on average, retail investment shifts away from single stocks towards passive index funds following the adoption of generative AI advice. I supplement these monthly estimates with high-frequency, ticker-level evidence on the implementation of particular recommendations. Using a local LLM, I identify ticker-specific buy and sell recommendations in each response; \pinkaddition{Appendix~\ref{app:prompt} reports the classification prompt.} These ticker-level recommendations are then linked to investments made in the following 10 days.

Table~\ref{tab:implementation} reports the rate at which investors implement AI recommendations within 1, 2, 5, and 10 trading days. \restorednumber{36.2} percent of answers with buy-advice are implemented within 10 days. At the ticker-level, \restorednumber{18.5} percent of recommended securities are purchased. 72.6 percent of answers containing a ticker-level buy recommendation recommend more than one ticker, and thus the implementation rate at the answer level is higher.

\begingroup
\renewcommand{\purpleaddition}[1]{\greenreview{#1}}
\renewcommand{\redreview}[1]{\greenreview{#1}}

\notesblue{\greenreview{To compare the recommended securities with other contemporaneous investments, I construct two portfolios for each advice event. The first consists only of} the recommended securities. \greenreview{The second consists of the ``non-compliant'' investments, i.e.}\ \textcolor{reviewdarkred}{purchases by the same investor} \greenreview{following advice that do not match any of the recommendations.} Both portfolios use fixed initial weights. \greenreview{For both of these portfolios, I calculate market beta,} \greenreview{annualized volatility}, \greenreview{relative Sharpe-ratio loss, and maximum drawdown using a common 60-month return history. Table~\ref{tab:recommendation_alternative_comparison} reports how these portfolios differ.}}

\notesblue{\greenreview{The} \textcolor{proposedpurple}{portfolios} \greenreview{differ in terms of} \textcolor{proposedpurple}{the fund share, fees, and historical risk.} \textcolor{reviewdarkred}{The} \greenreview{relative Sharpe-ratio loss is} 10.7 percentage points \textcolor{reviewdarkred}{lower for recommended portfolios, falling from} 28.1 \textcolor{reviewdarkred}{to} 17.4 percent, \textcolor{reviewdarkred}{a} 38.1 percent \textcolor{reviewdarkred}{reduction.} \pinkaddition{They retain 82.6 percent of market Sharpe, compared with 71.9 percent for the alternative purchase portfolios.} \textcolor{reviewdarkred}{The} \greenreview{annualized volatility is} 11.27 percentage points lower \textcolor{reviewdarkred}{and the} \greenreview{market beta} \textcolor{reviewdarkred}{is} 0.231 lower\textcolor{reviewdarkred}{; the maximum peak-to-trough decline is} 10.35 percentage points smaller. \textcolor{reviewdarkred}{The} \greenreview{purchased-fund expense ratios are} \textcolor{reviewdarkred}{9.09} \greenreview{basis points lower} \textcolor{reviewdarkred}{for advice-following purchases} \greenreview{than for other} \textcolor{reviewdarkred}{post-advice purchases (Table~\ref{tab:advice_following_purchase_characteristics}).}}

\notesblue{\greenreview{Figure~\ref{fig:advice_purchase_characteristics} in addition reports how both implemented recommendations and other investments line up with pre-advice portfolio} \textcolor{reviewdarkred}{characteristics.} \greenreview{It shows that market betas tend to be lower for} \textcolor{reviewdarkred}{advice-following purchases than for ``non-compliant'' purchases.} \greenreview{Annualized volatility is} \textcolor{reviewdarkred}{also lower. Underlying-asset} \greenreview{HHI is} \textcolor{reviewdarkred}{lower for advice-following purchases} \greenreview{than for other} \textcolor{reviewdarkred}{purchases.} \greenreview{The ETF/fund share of purchases is} \textcolor{reviewdarkred}{higher for advice-following purchases.} \greenreview{Relative Sharpe-ratio loss is lower} \textcolor{reviewdarkred}{for advised purchase portfolios} \greenreview{than for other} \textcolor{reviewdarkred}{purchase portfolios.} Comparisons are made within investor and response window. \textcolor{proposedpurple}{Figure~\ref{fig:advice_purchase_characteristics} also addresses concerns about the \textcolor{reviewdarkred}{sycophancy} of \textcolor{reviewdarkred}{generative} AI advice in financial \textcolor{reviewdarkred}{contexts}: recommendations differ from non-recommended investments along several dimensions, and \textcolor{reviewdarkred}{similarly} also differ from \textcolor{reviewdarkred}{existing} \textcolor{reviewdarkred}{portfolio} holdings.}}

\endgroup

\newcommand{\mainAdvicePurchaseCharacteristicsFigure}{%
\begin{figure}[!htbp]
\centering
\includegraphics[width=\paperfigwidth]{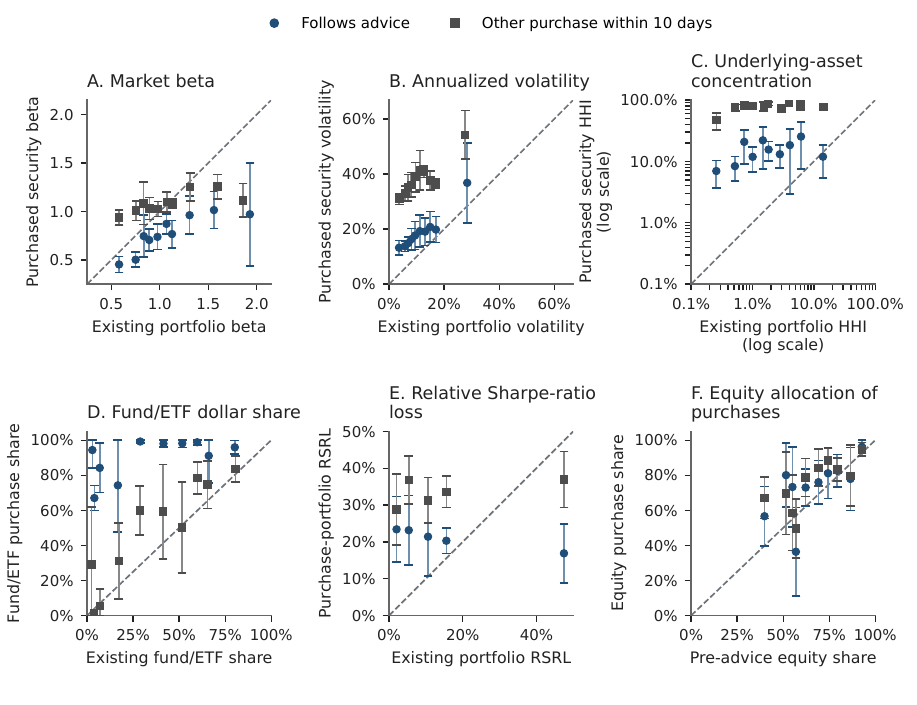}
\caption{\greenreview{Advice-following trades and existing portfolio characteristics}}
\label{fig:advice_purchase_characteristics}
\begin{minipage}{\paperfigwidth}
\footnotesize\textit{Notes:} {\color{black} This figure plots \redreview{equal-event means} within \redreview{five groups of the corresponding pre-advice characteristic}. The error bars indicate \redreview{95 percent} confidence intervals, with standard errors clustered by \redreview{individual}. \redreview{Relative Sharpe-ratio loss} is computed following \redreview{\citet{CalvetCampbellSodini2007}}.}
\end{minipage}
\end{figure}
}

\mainAdvicePurchaseCharacteristicsFigure

\FloatBarrier

\purpleaddition{Table~\ref{tab:advice_following_purchase_characteristics} reports both} \redreview{purchase composition and the risk and fee characteristics of purchased securities}\purpleaddition{. Transactions that match AI advice}\redreview{, relative to other post-advice purchases,} \purpleaddition{are 36.34 percentage points more likely to be diversified funds, 40.86 percentage points less likely to be individual stocks, 10.66 percentage points more likely to be broad passive equity funds, and have expense ratios that are 9.09 basis points lower.}

In addition to immediate adherence to advice, I examine whether advice accumulates in retail investors' portfolios. Even if investors implement generative AI advice, adherence could be temporary and shifts in allocations may not be economically meaningful.
Figure~\ref{fig:portfolio_accumulation} plots the share of investors' final observed noncash portfolios invested in AI-advised tickers against time since first advice and cumulative interactions. For this figure, I restrict to buy advice that introduces a ticker that is neither mentioned in the prompt nor recorded in the investor's transaction history before the recommendation. Panel A plots the advised share against cumulative interactions; Panel B plots it against days since first advice. At the final observed portfolio date, 30.6 percent of investors hold at least one \purpleaddition{ticker introduced to them by gen AI advice}.

\newcommand{\appendixPortfolioAccumulationFigure}{%
\begin{figure}[!htbp]
\centering
\includegraphics[width=\paperfigwidth]{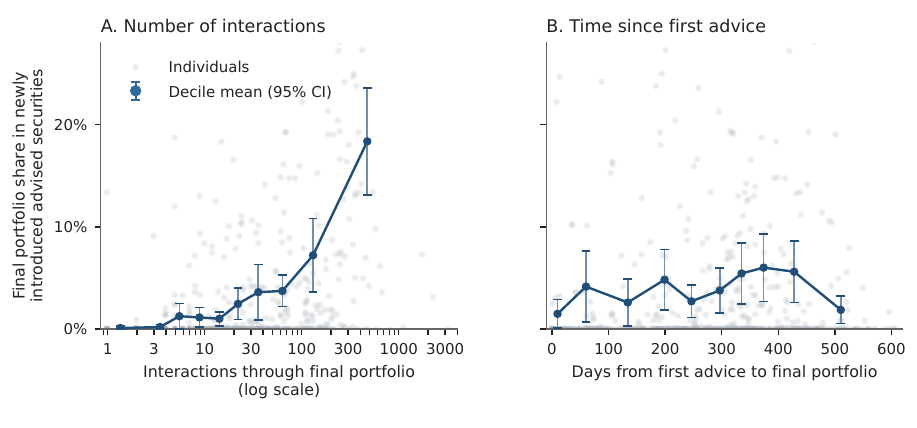}
\caption{Accumulation of newly introduced advised investments in investor portfolios}
\label{fig:portfolio_accumulation}
\begin{minipage}{0.84\textwidth}
\footnotesize\textit{Notes:} {\color{black} This figure shows the relationship between \redreview{advice exposure and the advised share of the final observed positive noncash portfolio}. I define \redreview{advised securities} as \redreview{exact-ticker buy recommendations absent from the individual's prompt and prior transaction history}. The horizontal axis measures \redreview{cumulative classified answer interactions on a logarithmic scale} in Panel A and \redreview{days since first advice} in Panel B. \redreview{Gray} points represent \redreview{individuals}; \redreview{blue} points report means within \redreview{deciles}, with \redreview{95 percent} confidence intervals.}
\end{minipage}
\end{figure}
}

\appendixPortfolioAccumulationFigure

\FloatBarrier

\Needspace{8\baselineskip}
\purpleaddition{\redreview{Figure}~\ref{fig:broad_advised_exposure} reports the \redreview{same} accumulation statistics but instead for any ticker recommended by AI. For heavier users, a higher share of their portfolio is ``advised'' in the \redreview{sense} that they have received AI \redreview{ticker-level} advice.} \greenreview{Taken together, these figures provide descriptive ticker-level evidence that investors hold securities introduced by generative AI. The evidence in this section complements the main DID estimates in Section~\ref{sec:main_results} by linking transactions and holdings to recommendations received in specific conversations.}

\subsection{\redreview{Who Takes Advice, and Why?}}\label{sec:personalization}

\purpleaddition{Implementation varies substantially across users and \redreview{over} time. \redreview{Individual fixed effects explain 26.4 percent of the variation in answer-level implementation; adding answer-date fixed effects raises this share to 33.9 percent.} A possible \redreview{explanation} for this variation is variation in how the advice is given. Overall, the high \redreview{implementation} rates of advice contrast \redreview{with those in} comparable human-advice settings\redreview{: \citet{BhattacharyaEtAl2012} report that only about 5 percent of investors offered free, unbiased advice obtain it, and those who do follow little of it.} One dimension along which \redreview{generative AI} advice \redreview{may differ from human advice is the degree of personalization. \citet{FoersterEtAl2017} find that Canadian financial advisers provide limited customization of clients' portfolios.} The \redreview{additional variation explained by answer-date fixed effects} may point towards market \redreview{conditions influencing} when individuals are willing to implement advice\redreview{. I also examine whether recent portfolio returns are associated with implementation.}}

\purpleaddition{To explore these hypotheses, I regress \redreview{implementation} on \redreview{personalization}. Table~\redreview{\ref{tab:personalization_measures}} reports \redreview{estimates} from this regression. \redreview{Including answer-date purchases, the implementation rate is 43.06 percent.} Personalization is measured in \redreview{two} different ways: first, using a local LLM directly to \redreview{assign a personalization} score. Second, this measure is compared to one \redreview{constructed} from summing up personalization details \redreview{across} the following four categories: \redreview{portfolio state, life details, preferences and constraints, and goals}. The correlation between these two \redreview{measures} is \redreview{0.78}.}

\purpleaddition{Panel A reports \redreview{results} for the \redreview{LLM-generated} measure, \redreview{and Panel} B for \redreview{the number of personalization details}. One standard \redreview{deviation} increase in personalization \redreview{details (4.92 details)} \redreview{is associated with a 5.14-percentage-point} higher \redreview{implementation} rate. \redreview{This} estimate is robust to adding individual and date \redreview{fixed effects}: with \redreview{two-way fixed effects}, \redreview{the association} is \redreview{3.40 percentage points}. For the other \redreview{measure}, the \redreview{estimates are 5.64} and \redreview{3.23 percentage points, respectively}.}

\begin{table}[H]
\centering
\caption{Personalization measures and advice implementation}
\label{tab:personalization_measures}
\begin{threeparttable}
\footnotesize\renewcommand{\arraystretch}{1.12}
\setlength{\tabcolsep}{4pt}
\begin{tabularx}{\textwidth}{@{}>{\raggedright\arraybackslash}X*{4}{>{\centering\arraybackslash}p{0.115\textwidth}}@{}}
\toprule
 & \multicolumn{4}{c}{\textcolor{reviewdarkred}{Advice implementation within ten trading days}} \\
\cmidrule(lr){2-5}
 & (1) & (2) & (3) & (4) \\
\midrule
\multicolumn{5}{l}{\textit{Panel A. LLM personalization score}} \\
LLM personalization score & \textcolor{reviewdarkred}{2.71\sym{***}} & \textcolor{reviewdarkred}{1.71\sym{***}} & \textcolor{reviewdarkred}{1.57\sym{***}} & \textcolor{reviewdarkred}{1.55\sym{***}} \\
 & (0.66) & \textcolor{reviewdarkred}{(0.38)} & \textcolor{reviewdarkred}{(0.34)} & \textcolor{reviewdarkred}{(0.29)} \\
\addlinespace[0.3em]
\textcolor{reviewdarkred}{One-standard-deviation increase (pp)} & \textcolor{reviewdarkred}{5.64\sym{***}} & \textcolor{reviewdarkred}{3.56\sym{***}} & \textcolor{reviewdarkred}{3.26\sym{***}} & \textcolor{reviewdarkred}{3.23\sym{***}} \\
 & \textcolor{reviewdarkred}{(1.38)} & \textcolor{reviewdarkred}{(0.79)} & \textcolor{reviewdarkred}{(0.70)} & \textcolor{reviewdarkred}{(0.61)} \\
$R^2$ & \textcolor{reviewdarkred}{0.013} & \textcolor{reviewdarkred}{0.256} & 0.140 & \textcolor{reviewdarkred}{0.332} \\
\addlinespace
\multicolumn{5}{l}{\textit{Panel B. Number of personalization details}} \\
Number of personalization details & \textcolor{reviewdarkred}{1.04\sym{***}} & \textcolor{reviewdarkred}{0.67\sym{***}} & \textcolor{reviewdarkred}{0.65\sym{**}} & \textcolor{reviewdarkred}{0.69\sym{***}} \\
 & \textcolor{reviewdarkred}{(0.35)} & (0.17) & \textcolor{reviewdarkred}{(0.26)} & (0.13) \\
\addlinespace[0.3em]
\textcolor{reviewdarkred}{One-standard-deviation increase (pp)} & \textcolor{reviewdarkred}{5.14\sym{***}} & \textcolor{reviewdarkred}{3.30\sym{***}} & \textcolor{reviewdarkred}{3.19\sym{**}} & \textcolor{reviewdarkred}{3.40\sym{***}} \\
 & \textcolor{reviewdarkred}{(1.71)} & \textcolor{reviewdarkred}{(0.81)} & \textcolor{reviewdarkred}{(1.26)} & \textcolor{reviewdarkred}{(0.62)} \\
$R^2$ & \textcolor{reviewdarkred}{0.011} & \textcolor{reviewdarkred}{0.256} & \textcolor{reviewdarkred}{0.140} & \textcolor{reviewdarkred}{0.333} \\
\addlinespace
\midrule
Outcome mean (\%) & \textcolor{reviewdarkred}{43.06} & \textcolor{reviewdarkred}{43.06} & \textcolor{reviewdarkred}{43.06} & \textcolor{reviewdarkred}{43.06} \\
Individual fixed effects & No & Yes & No & Yes \\
Answer-date fixed effects & No & No & Yes & Yes \\
\bottomrule
\end{tabularx}
\begin{tablenotes}[flushleft]\footnotesize
\item \textit{Notes:} {\color{black} This table reports \redreview{separate linear probability models} of \redreview{implementation} on \redreview{personalization}. The dependent variable is an indicator equal to one if \redreview{at least one recommended security is purchased on the answer date or during trading days 1--10 afterward}. I measure \redreview{personalization} in two ways: \redreview{the LLM's 1--10 score} in Panel A and \redreview{the number of recorded details about portfolio state, life details, preferences and constraints, and goals within each answer} in Panel B. The correlation between the two measures is \redreview{0.78}. Coefficients are reported in \redreview{percentage points per additional score point or detail}, and for \redreview{a one-standard-deviation increase in the same measure}. Each specification includes \redreview{only that measure and the indicated fixed effects}. Standard errors are clustered at the \redreview{individual} level and reported in parentheses. Significance levels: $^{*}p<0.10$, $^{**}p<0.05$, $^{***}p<0.01$.}
\end{tablenotes}
\end{threeparttable}
\end{table}

\begin{figure}[H]
\centering
\includegraphics[width=\paperfigwidth,height=194.4bp,keepaspectratio]{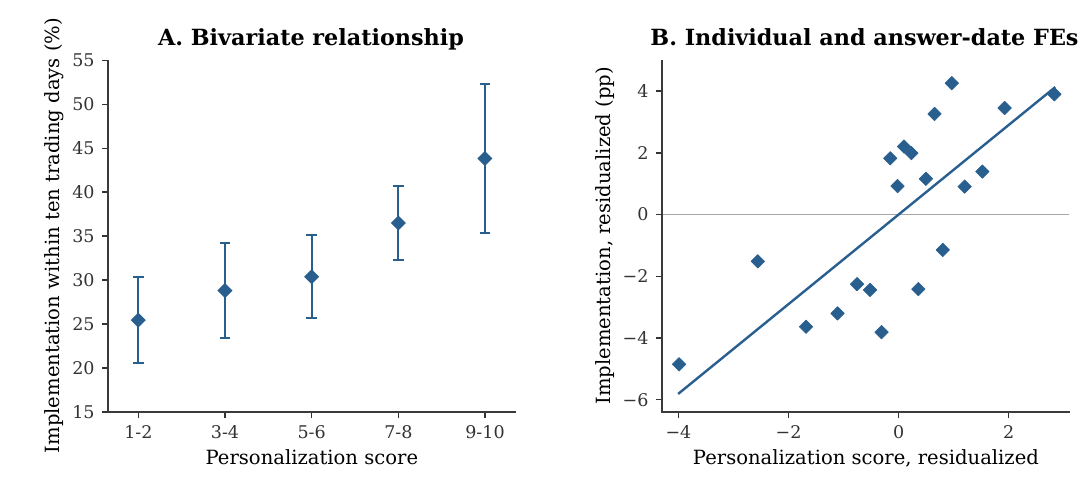}
\caption{Personalization and implementation within ten trading days}
\label{fig:personalization-implementation-binscatter}
\end{figure}

\Needspace{3\baselineskip}
{\color{black} Figure~\redreview{\ref{fig:personalization-implementation-binscatter}} shows a \redreview{positive} relationship between \redreview{personalization and implementation using purchases during trading days 1--10 after the answer}. \redreview{Panel A plots raw implementation rates across five personalization-score bands. Panel B shows that the positive relationship remains after controlling for individual and exact answer-date fixed effects.} A \redreview{one-point} increase in \redreview{the personalization score} is associated with a \redreview{1.45}-percentage-point increase in \redreview{implementation} \redreview{(standard error 0.28). Thus, the relationship is not explained solely by persistent differences across investors or factors common to answers received on the same date.}}

\purpleaddition{Table~\ref{tab:portfolio_detail_mechanism} reports the impact of different personalization categories. A unique feature of the portfolio-related personalization is that it is driven by the portfolio context the AI assistant has access to. It is thus not subject to confounding features of the investor-written prompt. Some portfolio details appear in 70 percent of answers that provide ticker-level advice.}

\notesblue{Panel \redreview{A} of \Cref{tab:portfolio_detail_mechanism} shows that \redreview{implementation is higher when advice uses account-location, cash, and transaction or gains-and-loss details}. These coefficients remain statistically significant after controlling for \redreview{individual and answer-date fixed effects}. In this specification, \redreview{these details} are associated with \redreview{3.17, 4.01, and 3.54} percentage points higher \redreview{implementation}, respectively. These results are consistent with the idea that \redreview{practical account information makes recommendations easier to evaluate and implement}.}

\notesblue{Panel \redreview{B} of \Cref{tab:portfolio_detail_mechanism} shows that \redreview{concentration mentions are associated with a larger increase in the fund share of new purchases}. Among \redreview{first broad-fund-advice events}, \redreview{a concentration mention} is associated with a \redreview{5.11}-percentage-point larger increase in \redreview{the fund share of positive purchase dollars over the following four weeks} (standard error \redreview{2.54}) in the \redreview{preferred receiver-only, trait-adjusted specification}. The corresponding estimate in the \redreview{full stacked specification} is \redreview{5.43} percentage points. These results are consistent with the idea that \redreview{drawing attention to portfolio concentration encourages purchases of diversified funds}.}

\notesblue{The results in Table~\ref{tab:performance_implementation} show that \redreview{investors are more likely to implement advice following weak short-run portfolio performance}. In column \redreview{(2)}, a \redreview{1}-percentage-point lower \redreview{five-day portfolio return relative to VTI} is associated with a \redreview{1.93}-percentage-point higher \redreview{implementation rate} (standard error \redreview{0.66}).} \redreview{This pattern is not robust across return horizons and portfolio definitions (Tables~\ref{tab:performance_implementation} and~\ref{tab:stock_performance_implementation}).}

\newcommand{\appendixImplementationTable}{%
\begin{table}[!htbp]
\centering
\caption{Advice implementation}
\label{tab:implementation}
\begin{threeparttable}
\footnotesize
\renewcommand{\arraystretch}{1.00}
\begin{tabular*}{0.96\textwidth}{@{\extracolsep{\fill}}lcccc@{}}
\toprule
& \multicolumn{4}{c}{Trading days after the answer} \\
\cmidrule(lr){2-5}
& 1 & 2 & 5 & 10 \\
\midrule
\multicolumn{5}{l}{\listedreview{\textit{Panel A. Answer-level implementation}}} \\
\listedreview{Constant (\%)} & 16.6\listedreview{\sym{***}} & 23.8\listedreview{\sym{***}} & 32.0\listedreview{\sym{***}} & \restorednumber{36.2}\listedreview{\sym{***}} \\
\listedreview{} & \listedreview{(2.15)} & \listedreview{(2.52)} & \listedreview{(2.59)} & \listedreview{(2.43)} \\
\listedreview{$R^2$} & \listedreview{0.000} & \listedreview{0.000} & \listedreview{0.000} & \listedreview{0.000} \\
\addlinespace
\multicolumn{5}{l}{\listedreview{\textit{Panel B. Ticker-level implementation}}} \\
\listedreview{Constant (\%)} & 9.0\listedreview{\sym{***}} & 12.6\listedreview{\sym{***}} & 16.8\listedreview{\sym{***}} & \restorednumber{18.5}\listedreview{\sym{***}} \\
\listedreview{} & \listedreview{(2.29)} & \listedreview{(2.60)} & \listedreview{(2.70)} & \listedreview{(2.46)} \\
\listedreview{$R^2$} & \listedreview{0.000} & \listedreview{0.000} & \listedreview{0.000} & \listedreview{0.000} \\
\listedreview{Individual fixed effects} & \listedreview{No} & \listedreview{No} & \listedreview{No} & \listedreview{No} \\
\listedreview{Answer-date fixed effects} & \listedreview{No} & \listedreview{No} & \listedreview{No} & \listedreview{No} \\
\midrule
\multicolumn{5}{l}{\listedreview{\textit{Panel C. Ten-day regressions with fixed effects}}} \\
\listedreview{} & \listedreview{Pooled} & \listedreview{Individual FE} & \listedreview{Date FE} & \listedreview{Both FE} \\
\listedreview{} & \listedreview{(1)} & \listedreview{(2)} & \listedreview{(3)} & \listedreview{(4)} \\
\addlinespace
\listedreview{Answer-level outcome mean (\%)} & \listedreview{\restorednumber{36.2}} & \listedreview{\restorednumber{36.2}} & \listedreview{\restorednumber{36.2}} & \listedreview{\restorednumber{36.2}} \\
\listedreview{Answer-level $R^2$} & \listedreview{0.000} & \listedreview{0.264} & \listedreview{0.137} & \listedreview{0.339} \\
\addlinespace
\listedreview{Ticker-level outcome mean (\%)} & \listedreview{\restorednumber{18.5}} & \listedreview{\restorednumber{18.5}} & \listedreview{\restorednumber{18.5}} & \listedreview{\restorednumber{18.5}} \\
\listedreview{Ticker-level $R^2$} & \listedreview{0.000} & \listedreview{0.223} & \listedreview{0.151} & \listedreview{0.281} \\
\addlinespace
\listedreview{Individual fixed effects} & \listedreview{No} & \listedreview{Yes} & \listedreview{No} & \listedreview{Yes} \\
\listedreview{Answer-date fixed effects} & \listedreview{No} & \listedreview{No} & \listedreview{Yes} & \listedreview{Yes} \\
\bottomrule
\end{tabular*}

\begin{tablenotes}[flushleft]\footnotesize
\item \textit{Notes:} {\color{black} Panels A and B report \redreview{cumulative implementation rates (percent) from constant-only regressions}. Implementation requires \redreview{a purchase of any recommended security in an answer (A) or the specific ticker (B)}. Panel C adds \redreview{the indicated fixed effects to the ten-day regressions}. The sample consists of \redreview{buy advice with ten trading days of follow-up}. Standard errors, clustered by \redreview{individual}, are in parentheses. $^{*}p<0.10$, $^{**}p<0.05$, $^{***}p<0.01$.}

\end{tablenotes}
\end{threeparttable}
\end{table}
}

\subsection{Financial Vocabulary in Subsequent Prompts}\label{sec:learning}

\purpleaddition{I find suggestive evidence that investors learn from interacting with generative AI: financial terms used in AI answers are more likely to appear in investors' subsequent prompts, including in later conversations. Whether AI helps individuals acquire knowledge, beyond providing answers to their immediate questions, is a central issue in the literature on AI and learning \citep{BrynjolfssonLiRaymond2025,BastaniEtAl2025}. I examine one potential indication of learning: whether individuals subsequently use financial concepts introduced by generative AI in their own questions. To do so, I estimate the effect of AI introducing a financial concept on subsequent prompts by investors.}

I estimate the following regression at the individual--concept--conversation level:
\begin{equation}
Y_{ic,j+1}=\beta\,\mathrm{AIIntro}_{icj}+\alpha_i+\tau_{w(j)}+\varepsilon_{icj},
\label{eq:concept-learning}
\end{equation}

The outcome variable, $Y_{ic,j+1}$, equals one if individual $i$ uses concept $c$ in the first prompt of conversation $j+1$. The sample requires the next conversation to occur within 90 days. My main variable of interest is $\mathrm{AIIntro}_{icj}$, an indicator that equals one if generative AI uses the concept in conversation $j$ before the individual has used it in that or any earlier conversation. I include individual fixed effects, $\alpha_i$, and calendar-week fixed effects, $\tau_{w(j)}$, where $w(j)$ denotes the week of conversation $j$. Standard errors are clustered by individual.

For each individual and concept, the sample retains conversations until the first observed use by either the individual or AI. I group different forms of the same word under one concept. The main estimates pool four concepts: fund, allocation, diversification, and index. I add volatility, concentration, and risk for the concept-specific examples in Panel B of Table~\ref{tab:user_learning_evidence}.

\begin{table}[H]
\centering
\caption{AI introduction and subsequent use of financial concepts}
\label{tab:user_learning_evidence}
\begin{threeparttable}
\footnotesize
\renewcommand{\arraystretch}{0.98}
\setlength{\tabcolsep}{4pt}
\begin{tabularx}{0.94\textwidth}{@{}l*{3}{>{\centering\arraybackslash}X}@{}}
\toprule
& \multicolumn{3}{c}{Individual uses concept in first prompt of next conversation} \\
\cmidrule(lr){2-4}
& (1) & (2) & (3) \\
\midrule
\multicolumn{4}{l}{\textit{Panel A. Pooled estimate}} \\
AI introduces concept & 3.19\sym{***} & 2.07\sym{***} & 1.98\sym{***} \\
& (0.54) & (0.60) & (0.61) \\
\addlinespace[2pt]
Outcome mean & 4.67 & 4.67 & 4.67 \\
Total $R^2$ & 0.005 & 0.196 & 0.204 \\
Individual fixed effects & No & Yes & Yes \\
Calendar-week fixed effects & No & No & Yes \\
\bottomrule
\addlinespace[0.7em]
\toprule
\multicolumn{4}{l}{\textit{Panel B. Examples of concept-specific estimates}} \\
\midrule
Concept & Estimate & Concept & Estimate \\
\midrule
Fund & 4.43\sym{***} & Allocation & 8.16\sym{***} \\
 & (0.93) &  & (1.17) \\
Diversification & 4.52\sym{***} & Volatility & -3.36\sym{***} \\
 & (0.98) &  & (0.36) \\
Concentration & -2.46\sym{***} & Risk & 11.21\sym{***} \\
 & (0.49) &  & (1.34) \\
\bottomrule
\end{tabularx}
\begin{tablenotes}[flushleft]
\item \textit{Notes:} {\color{black} The unit of observation is \redreview{an individual--concept--conversation}. The sample includes \redreview{conversations up to the first observed use of the concept by either the individual or AI}. The dependent variable is an indicator equal to one if \redreview{the individual uses the concept in the first prompt of the next conversation, within 90 days}. The main regressor is an indicator equal to one if \redreview{generative AI first introduces the concept}. Panel A pools \redreview{fund, allocation, diversification, and index}. Panel B adds \redreview{volatility, concentration, and risk} and reports \redreview{six examples from the seven-concept model with individual and calendar-week fixed effects}. \redreview{Different forms of the same word are grouped together.} Coefficients and means are expressed in \redreview{percentage points}. Column \redreview{(1)} includes \redreview{no fixed effects}; column \redreview{(2)} adds \redreview{individual} fixed effects; column \redreview{(3)} adds \redreview{calendar-week} fixed effects. Standard errors are clustered at the \redreview{individual} level and reported in parentheses. Significance levels: $^{*}p<0.10$, $^{**}p<0.05$, $^{***}p<0.01$.}
\end{tablenotes}
\end{threeparttable}
\end{table}

{\color{black} Panel A of Table~\redreview{\ref{tab:user_learning_evidence}} shows a \redreview{positive} relationship between \redreview{AI introduction and subsequent use of financial concepts}. After controlling for \redreview{individual and calendar-week} fixed effects, the estimated coefficient is \redreview{1.98 percentage points (standard error 0.61)}, compared with \redreview{an outcome mean of 4.67 percent}. The coefficients \redreview{decline} with the inclusion of \redreview{fixed effects}, but remain \redreview{positive and statistically significant}.}

{\color{black} Panel B reports the results separately for \redreview{individual concepts}. The coefficients on \redreview{fund, allocation, diversification, and risk} are \redreview{positive and statistically significant}. In contrast, the coefficients on \redreview{volatility and concentration} are \redreview{negative and statistically significant}.}

\providecommand{\listedreview}[1]{#1}
\begin{table}[H]
\centering
\caption{Algorithmically selected financial terms and subsequent individual use}
\label{tab:user_learning_agnostic}
\begin{threeparttable}
\footnotesize
\renewcommand{\arraystretch}{0.96}
\setlength{\tabcolsep}{4pt}
\begin{tabularx}{0.94\textwidth}{@{}l*{3}{>{\centering\arraybackslash}X}@{}}
\toprule
\multicolumn{4}{l}{\textit{Panel A. Prevalence-based term selection}} \\
\midrule
Term & AI answers (\%) & Individual prompts (\%) & Ratio \\
\midrule
Exposure & 37.6 & 6.0 & 6.3$\times$ \\
Allocation & 31.3 & 6.1 & 5.1$\times$ \\
IRA & 30.2 & 5.0 & 6.1$\times$ \\
Yield & 21.4 & 1.6 & 13.1$\times$ \\
Volatility & 20.6 & 0.6 & 36.4$\times$ \\
Diversification & 17.7 & 2.5 & 7.0$\times$ \\
Liquidity & 13.5 & 0.6 & 24.5$\times$ \\
Roth & 13.2 & 0.9 & 15.6$\times$ \\
\bottomrule
\addlinespace[0.7em]
\toprule
\multicolumn{4}{l}{\textit{Panel B. Subsequent use in the next conversation}} \\
\midrule
& (1) & (2) & (3) \\
AI introduces term & 2.94\sym{***} & 2.52\sym{***} & 2.50\sym{***} \\
& (0.31) & (0.33) & (0.33) \\
\addlinespace[2pt]
Outcome mean & 2.08 & 2.08 & 2.08 \\
Total $R^2$ & 0.006 & 0.069 & 0.071 \\
Individual fixed effects & No & Yes & Yes \\
Calendar-week fixed effects & No & No & Yes \\
\bottomrule
\end{tabularx}
\begin{tablenotes}[flushleft]
\item \textit{Notes:} {\color{black} Panel A reports \redreview{the prevalence of selected financial terms that meet the screen}. I retain \redreview{exact words or phrases appearing in at least 10 percent of AI answers and at least three times as often in answers as in individual prompts}. \redreview{Selection does not use subsequent individual language.} I measure \redreview{prevalence} as \redreview{the share of individual-written prompt--answer events containing the term}. Panel B repeats \redreview{the risk-set construction and outcome in Table~\ref{tab:user_learning_evidence}} for \redreview{the eight terms shown in Panel A}. Coefficients and means are expressed in \redreview{percentage points}. Column \redreview{(1)} includes \redreview{no fixed effects}; column \redreview{(2)} adds \redreview{individual} fixed effects; column \redreview{(3)} adds \redreview{calendar-week} fixed effects. Standard errors are clustered at the \redreview{individual} level and reported in parentheses. Significance levels: $^{*}p<0.10$, $^{**}p<0.05$, $^{***}p<0.01$.}
\end{tablenotes}
\end{threeparttable}
\end{table}

\purpleaddition{Table~\ref{tab:user_learning_agnostic} approaches the selection of relevant terms \redreview{systematically}. It retains only terms that appear \redreview{at least three times} as often in AI answers \redreview{as in} prompts \redreview{and that appear in} at least 10 percent of AI answers. \redreview{Appendix Table} \redreview{\ref{tab:all_prevalence_selected_terms}} reports \redreview{the retained financial terms} that meet \redreview{these criteria}. Panel A \redreview{reports the prevalence of selected financial terms in AI answers and prompts.}}

\FloatBarrier

\section{Conclusion}\label{sec:conclusion}

Generative AI has become one of the most rapidly adopted technologies. This rapid adoption extends to financial advice, with a recent Investing.com survey reporting that nearly two-thirds of U.S. retail investors have used generative AI tools to assist with investment decisions \citep{Investing2026}.

This paper offers the first assessment, to my knowledge, of how generative AI financial advice affects observed investment decisions and portfolio allocations. Using linked records of investors' questions, AI answers, security-level recommendations, transactions, and holdings, I find that generative AI predominantly recommends funds in response to open-ended requests for investment ideas. After investors begin using generative AI, their purchases shift toward broad passive index funds, and this shift subsequently appears in portfolio holdings. The securities they purchase carry less idiosyncratic risk, and the funds they select charge lower fees. These portfolio changes address problems widely documented in household finance: retail investors often hold under-diversified portfolios and bear uncompensated idiosyncratic risk \citep{CalvetCampbellSodini2007,BadarinzaCampbellRamadorai2016}, and they frequently select investment products with unnecessarily high fees or otherwise undesirable fund characteristics \citep{ChoiLaibsonMadrian2010,BaileyKumarNg2011}.

This shift in investment behavior is driven by AI advice consistently directing investors toward greater diversification through low-cost index investing, as prescribed by standard financial theory \citep{Markowitz1952,CampbellViceira2002,Campbell2006}. I find high rates of advice implementation. This is notable given extensive evidence that changing household financial behavior is difficult \citep{MadrianShea2001,BhattacharyaEtAl2012,FernandesLynchNetemeyer2014,AndersenEtAl2020}. I find suggestive evidence that one feature of AI advice that may distinguish it from more generic sources of financial guidance is its ability to identify risks in an investor's existing portfolio. By calling attention to portfolio concentration, generative AI may change investors' beliefs about the riskiness of their holdings and make them more willing to direct subsequent purchases toward diversified funds.

Overall, my results show that generative AI advice directs investors toward diversified, low-cost index funds and that investors implement a substantial share of this guidance. The resulting changes appear in both purchases and portfolio holdings, reducing idiosyncratic risk and fund expenses. Future research using larger samples and longer account histories can determine whether these individual-level effects persist and aggregate into meaningful changes in fund flows, security demand, trading, and prices.

\clearpage
\appendix
\thispagestyle{plain}
{\LARGE\bfseries Appendix\par}
\counterwithin{table}{section}
\counterwithin{figure}{section}
\AddToHook{env/table/after}{\clearpage}
\AddToHook{env/figure/after}{\clearpage}

\section{Data and Advice}\label{app:advice_demand}

\appendixSummaryStatisticsTable

\FloatBarrier

\appendixTurnoverComparisonTable

\FloatBarrier

\appendixInvestorComparisonTable

\FloatBarrier

\begin{figure}[!htbp]
\centering
\includegraphics[width=\paperfigwidth]{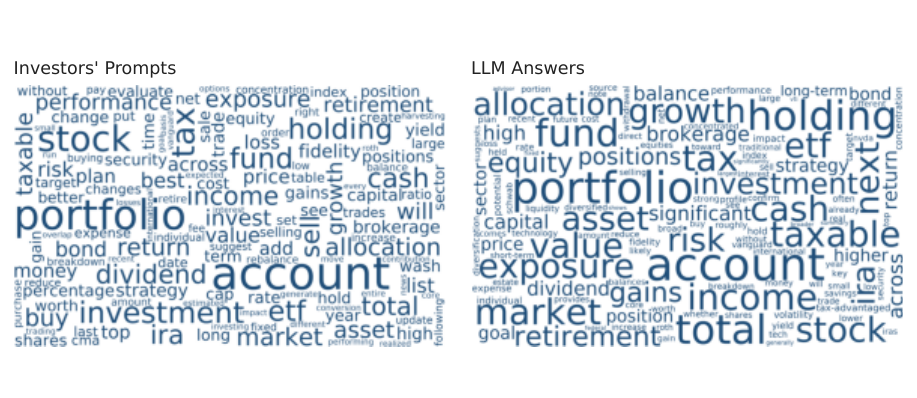}
\caption{Words used in individuals' prompts and LLM answers}
\label{fig:prompt_answer_wordclouds}
\begin{minipage}{\paperfigwidth}
\footnotesize\textit{Notes:} {\color{black} This figure summarizes \redreview{the words used in prompts and their corresponding AI answers}. The sample excludes \redreview{exact duplicate prompts}, and each \redreview{prompt--answer pair} receives equal weight. I measure \redreview{word frequency} as \redreview{the number of prompts or answers containing the word}. \redreview{Word size is proportional to frequency, with each panel normalized separately.} I exclude \redreview{common stopwords, conversational instructions, redaction markers, and platform artifacts}, and combine \redreview{plural variants of common financial terms}.}
\end{minipage}
\end{figure}

\FloatBarrier

\begingroup
\color{black}
\captionsetup{font={small,color=black},labelfont={bf,color=black}}
\clearpage
\section{Outcome Definitions}\label{app:definitions}

\subsection{Portfolio Construction}

I reconstruct \redreview{daily portfolios} from \redreview{transactions, transfers, reinvestments, and dividend receipts}. For positions that predate \redreview{the available transaction history}, the number of shares is calculated as \redreview{the recorded dividend or fund distribution} divided by \redreview{the corresponding CRSP distribution per share}. \redreview{Purchases, sales, reinvestments, and split adjustments update each position.}

The market value of each position is calculated as the shares held times the \redreview{daily closing} price per share. I calculate total portfolio value by summing \redreview{positions across linked accounts}. I compare \redreview{the reconstructed holdings} with \redreview{periodic holdings snapshots}. From these data, I construct daily measures of \redreview{market value, asset-class composition, concentration, and returns}.

\subsection{Variable Definitions}

I define the following portfolio shares:
\begin{align*}
\text{Equity share}
&= \frac{\text{Equity holdings}}{\text{Total portfolio value}} \times 100, \\[0.8em]
\text{Passive-fund portfolio share}
&= \frac{\text{Passive index fund holdings}}{\text{Total portfolio value}} \times 100, \\[0.8em]
\text{Individual-stock portfolio share}
&= \frac{\text{Individual-stock holdings}}{\text{Total portfolio value}} \times 100.
\end{align*}
Total portfolio value is the value of all holdings across linked accounts. For the regression outcomes, I use the following purchase and month-end equity shares:
\begin{align*}
\text{Passive-fund purchase share}
&= \frac{\text{Passive index fund purchases}}{\text{Purchases}} \times 100, \\[0.8em]
\text{Individual-stock purchase share}
&= \frac{\text{Individual-stock purchases}}{\text{Purchases}} \times 100, \\[0.8em]
\text{Passive-fund holdings share}
&= \frac{\text{Passive index fund holdings}}{\text{Equity holdings}} \times 100.
\end{align*}
Purchases and holdings are measured in dollars.

\begin{table}[!htbp]
\centering
\caption{Principal outcomes}
\label{tab:principal-outcomes}
\begin{threeparttable}
\small
\renewcommand{\arraystretch}{1.15}
\begin{tabularx}{0.96\textwidth}{>{\raggedright\arraybackslash}p{0.32\textwidth}X}
\toprule
Outcome & Definition \\
\midrule
Direct-index purchase share & The value of \redreview{CRSP D direct-index fund} purchases divided by the total value of purchases. \redreview{Leveraged, inverse, and alternative products} are excluded. \\
Net fund--stock tilt & Net purchases of \redreview{ETFs/funds} plus net sales of \redreview{individual stocks}, expressed as a percentage of \redreview{total absolute noncash trading}. \\
Fund purchase fee & \redreview{Purchase-dollar-weighted} expense ratio \redreview{(basis points; fee-covered purchases)}. \\
Response implementation & $1$ if \redreview{any exact recommendation in the answer is implemented}; $0$ otherwise. \\
Recommendation-level implementation & $1$ if \redreview{the specific security recommendation is implemented}; $0$ otherwise. \\
Unadvised passive purchase & \redreview{Passive-fund purchase without a recent same-ticker recommendation}. \\
\bottomrule
\end{tabularx}
\end{threeparttable}
\end{table}

\FloatBarrier

\endgroup

\clearpage
\section{Changes in Recommendation Actionability}\label{app:platform_changes}

\begin{figure}[H]
\centering
\includegraphics[width=\paperfigwidth]{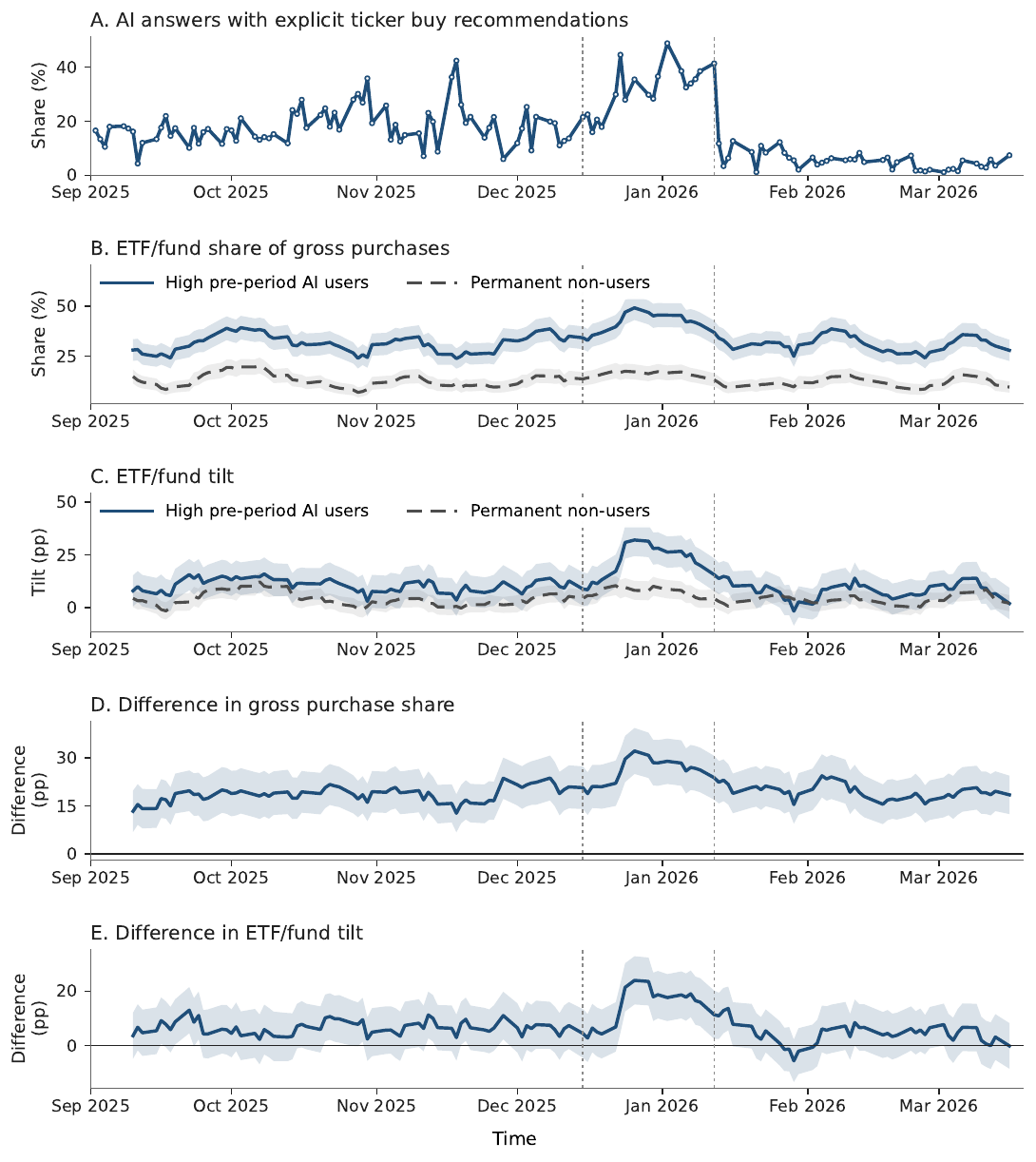}
\caption{\redreview{Recommendation actionability and ETF/fund purchases}}
\label{fig:platform_did}
\begin{minipage}{\paperfigwidth}
\setstretch{1.0}
\footnotesize\textit{Notes:} {\color{black} Panel A shows \redreview{the daily share of AI answers containing an explicit security-level buy or add recommendation}. Panels B and C compare \redreview{the highest pre-period AI-activity quartile with permanent non-users}. The measures are \redreview{the ETF/fund share of gross noncash purchase dollars} (B) and \redreview{fund purchases plus stock sales minus fund sales and stock purchases, divided by gross noncash trading} (C). Panels D and E report the differences between \redreview{these groups for B and C}. The shaded areas in \redreview{B--E} indicate \redreview{pointwise 95 percent} confidence intervals. \redreview{Standard errors use cross-investor variation in daily means.} Groups are defined using \redreview{AI activity from November 12, 2024 to August 31, 2025} and \redreview{held fixed}. The purchase measures are computed over \redreview{complete trailing-seven-session windows continuing across both platform-change dates; windows without relevant trades are zero}.}
\end{minipage}
\end{figure}

\begin{table}[!htbp]
\centering
\caption{System-prompt changes and gross ETF/fund purchase shares}
\label{tab:platform_did}
\begin{threeparttable}
\footnotesize
\renewcommand{\arraystretch}{1.00}
\begin{tabular*}{0.94\textwidth}{@{\extracolsep{\fill}}lcc@{}}
\toprule
& \multicolumn{1}{c}{High minus Pre} & \multicolumn{1}{c}{Low minus High} \\
& \multicolumn{1}{c}{(1)} & \multicolumn{1}{c}{(2)} \\
\midrule
Adjacent-phase DID & 8.13\sym{***} & -7.67\sym{***} \\
& (1.95) & (2.15) \\
\addlinespace
Observations & 15,316 & 15,316 \\
Calendar weeks & 28 & 28 \\
$R^2$ & 0.484 & 0.484 \\
Individual FE & \multicolumn{1}{c}{Yes} & \multicolumn{1}{c}{Yes} \\
Calendar-week FE & \multicolumn{1}{c}{Yes} & \multicolumn{1}{c}{Yes} \\
\bottomrule
\end{tabular*}
\begin{tablenotes}[flushleft]\footnotesize
\item \textit{Notes:} {\color{black} This table reports regressions of \redreview{the ETF/fund share of gross purchases} on \redreview{system-prompt changes}. The unit of observation is \redreview{an individual-calendar week}. The dependent variable is defined as \redreview{100 times ETF/fund gross purchase dollars divided by all positive-dollar noncash gross purchase dollars; weeks without purchases are zero}. The treated and comparison groups consist of \redreview{the highest pre-period AI-activity quartile and permanent non-users}, respectively. Columns \redreview{(1) and (2)} report \redreview{High minus Pre and Low minus High}, respectively, \redreview{as linear contrasts from the same regression}. All specifications include \redreview{individual and calendar-week} fixed effects. Standard errors are double-clustered by \redreview{individual and calendar week} and reported in parentheses. Significance levels: $^{*}p<0.10$, $^{**}p<0.05$, $^{***}p<0.01$.}
\end{tablenotes}
\end{threeparttable}
\end{table}

\clearpage

\section{Additional Results and Robustness Checks}\label{app:robustness}

\providecommand{\listedreview}[1]{#1}
\begin{table}[H]
\centering
\caption{Effects of AI Adoption on Purchase Characteristics}
\label{tab:purchase-characteristics}
\begin{threeparttable}
\footnotesize
\begin{tabular}{lccccc}
\toprule
& \multicolumn{3}{c}{Full purchase portfolio} & \makecell{Stock-only\\purchases} & \makecell{Fund expense\\ratio} \\
\cmidrule(lr){2-4}
& U.S. market & World market & \makecell{Welch BSWA\\\citep{Welch2022}} & U.S. market & Basis points \\
& (1) & (2) & (3) & (4) & (5) \\
\midrule
Post-adoption effect & $-0.146$\sym{***} & $-0.116$\sym{***} & $-0.122$\sym{***} & 0.011 & $-3.57$\sym{**} \\
& (0.042) & (0.031) & (0.037) & (0.024) & (1.41) \\
\midrule
DV mean & 2.67 & 2.77 & 2.27 & 3.57 & 29.05 \\
Individual fixed effects & Yes & Yes & Yes & Yes & Yes \\
Calendar-month fixed effects & Yes & Yes & Yes & Yes & Yes \\
\bottomrule
\end{tabular}
\begin{tablenotes}[flushleft]\footnotesize
\item \textit{Notes:} {\color{black} The dependent variable in columns \redreview{(1)--(4)} is \redreview{log idiosyncratic volatility under the indicated market model}. Columns \redreview{(1)--(3)} use \redreview{the combined monthly purchase portfolio}, while column \redreview{(4)} is restricted to \redreview{individual-stock purchases}. In column \redreview{(5)}, the dependent variable is \redreview{the purchase-dollar-weighted expense ratio of funds bought that month}. Standard errors are double-clustered by \redreview{individual and calendar month} and reported in parentheses. \redreview{Separately, CCS return loss (Calvet, Campbell, and Sodini, 2007) falls by 39.9 percent for the combined purchase portfolio\ifdefined\omitSupplementaryObservationCounts\fi.} Significance levels: $^{*}p<0.10$, $^{**}p<0.05$, $^{***}p<0.01$.}
\end{tablenotes}
\end{threeparttable}
\end{table}

\subsection{Purchase-Risk and Fund-Fee Distributions}

\begin{figure}[!htbp]
\centering
\includegraphics[width=\paperfigwidth,height=0.55\textheight,keepaspectratio]{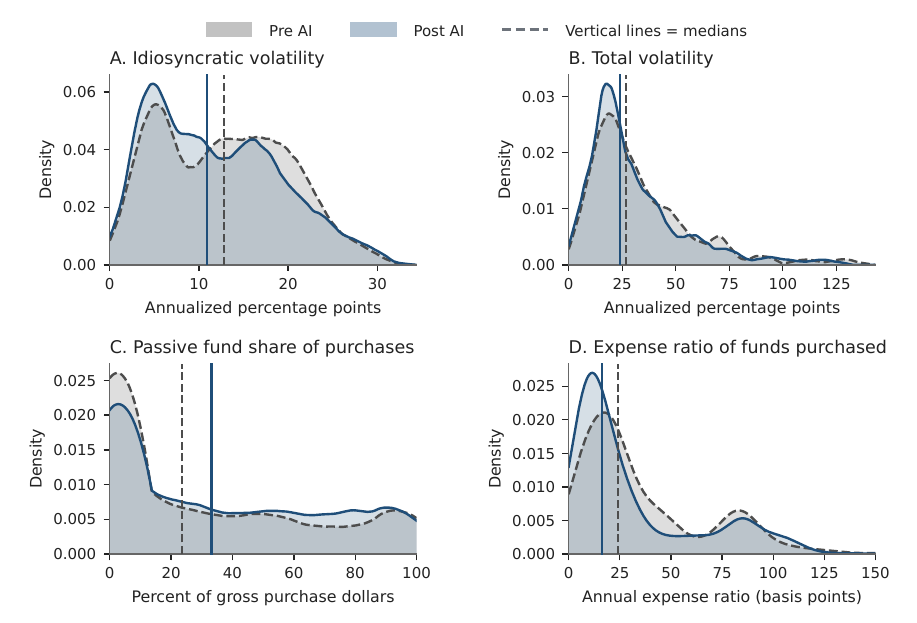}
\caption{Purchase-portfolio distributions before and after AI adoption}
\label{fig:pre_post_volatility}
\begin{minipage}{\paperfigwidth}
\footnotesize\textit{Notes:} {\color{black} This figure shows the distributions of \redreview{purchase-portfolio characteristics before and after AI adoption}. In Panels A--C, the sample consists of \redreview{available adopter observations in event months $-1$ and $+1$}, with \redreview{equal individual weights within each period; individuals need not appear in both periods}. Panels A and B measure \redreview{purchase-dollar-weighted annualized volatility}. Panel C measures \redreview{strict passive-index ETF and mutual-fund purchases as a share of purchases}. Panel D uses \redreview{monthly expense ratios in months $-9$ to $-1$ and $+1$ to $+9$}, weighted by \redreview{fee-covered fund-purchase dollars}. \redreview{Month 0 is excluded.} The curves show \redreview{kernel densities}, and the vertical lines indicate \redreview{full-sample medians}. \redreview{For plotting only, Panels A--C exclude observations at or above the pooled 99th percentile.}}
\par\smallskip\centering
\begin{tabular}{@{}lrrrr@{}}
\toprule Panel & Pre median & Post median & Change & $p$-value \\
\midrule
A. Idiosyncratic volatility (\%) & 12.77 & 10.93 & -1.84 & 0.004 \\
B. Total volatility (\%) & 26.60 & 24.10 & -2.50 & 0.005 \\
C. Passive-fund purchase share (\%) & 23.49 & 33.14 & +9.65 & 0.007 \\
D. Fund expense ratio (bp) & 24.14 & 16.18 & -7.96 & 0.031 \\
\bottomrule\end{tabular}\par\smallskip\raggedright
Changes equal post minus pre medians, in percentage points for Panels A--C and basis points for Panel D. Two-sided $p$-values test equality of the pre/post distributions. Tests use the full unsmoothed samples and do not adjust for calendar-time effects.

\end{minipage}
\end{figure}

\FloatBarrier

\appendixIdiosyncraticVolatilityFigure

\providecommand{\listedreview}[1]{#1}
\begin{table}[!htbp]
\centering
\caption{Concentration and volatility of individual-stock purchases}
\label{tab:stock-purchase-offset}
\begin{threeparttable}
\footnotesize
\renewcommand{\arraystretch}{1.02}
\begin{tabular*}{0.82\textwidth}{@{\extracolsep{\fill}}lccc@{}}
\toprule
& \makecell{Stock-purchase\\HHI} & \makecell{Log total\\volatility} & \makecell{Log idiosyncratic\\volatility} \\
& (1) & (2) & (3) \\
\midrule
AI adoption & 2.28 & 0.48 & 1.11 \\
 & (1.94) & (2.20) & (2.36) \\
\addlinespace[0.6em]
$R^2$ & 0.58 & 0.59 & 0.59 \\
Calendar-month FE & Yes & Yes & Yes \\
Individual FE & Yes & Yes & Yes \\
Outcome mean & 44.25 & 40.36 & 33.30 \\
\bottomrule
\end{tabular*}
\begin{tablenotes}[flushleft]\footnotesize
\item \textit{Notes:} {\color{black} This table reports \redreview{Sun--Abraham interaction-weighted} estimates averaged over \redreview{event months 1--9}. The sample is restricted to \redreview{months with total purchases of at least 0.5 percent of the opening portfolio and a positive individual-stock purchase}. The dependent variables in columns \redreview{(1)--(3)} are \redreview{100 times the sum of squared stock-purchase-dollar weights, log total volatility, and log idiosyncratic volatility}, respectively. I compute \redreview{volatility} using \redreview{the stocks purchased and a common November 2019--October 2024 return history}. Column \redreview{(3)} uses \redreview{CRSP value-weighted market-model residual volatility}. \redreview{Return coverage must reach 80 percent of stock purchase dollars.} \redreview{Log coefficients are multiplied by 100 and approximate percentage changes; outcome means are in levels.} All specifications include \redreview{individual and calendar-month} fixed effects. The omitted period is \redreview{month $-1$}. Standard errors are double-clustered by \redreview{individual and calendar month} and reported in parentheses. Significance levels: $^{*}p<0.10$, $^{**}p<0.05$, $^{***}p<0.01$.}
\end{tablenotes}
\end{threeparttable}
\end{table}

\FloatBarrier

\subsection{Fund-Purchase Fees}

\begin{table}[!htbp]
\centering
\caption{Robustness of fund-purchase fee estimates}
\label{tab:fee_robustness}
\begin{threeparttable}
\footnotesize
\renewcommand{\arraystretch}{1.00}
\setlength{\tabcolsep}{2pt}
\begin{tabular*}{0.98\textwidth}{@{\extracolsep{\fill}}lccccc@{}}
\toprule
& \multicolumn{1}{c}{Weighted} & \multicolumn{1}{c}{Two-way} & \multicolumn{1}{c}{Cohort-specific} & \multicolumn{1}{c}{Group-time} & \multicolumn{1}{c}{Any fund} \\
& \multicolumn{1}{c}{stacked DID} & \multicolumn{1}{c}{fixed effects} & \multicolumn{1}{c}{event study} & \multicolumn{1}{c}{ATT} & \multicolumn{1}{c}{purchase} \\
& \multicolumn{1}{c}{(1)} & \multicolumn{1}{c}{(2)} & \multicolumn{1}{c}{(3)} & \multicolumn{1}{c}{(4)} & \multicolumn{1}{c}{(5)} \\
\midrule
AI adoption & -2.18 & -3.43\sym{***} & -3.57\sym{**} & -3.73 & -2.20\sym{**} \\
& (2.29) & (1.30) & (1.41) & (2.38) & (0.91) \\
\bottomrule
\end{tabular*}
\begin{tablenotes}[flushleft]\footnotesize
\item \textit{Notes:} {\color{black} The dependent variable is \redreview{the purchase-dollar-weighted annual expense ratio of fee-covered ETF and mutual-fund purchases}, measured in \redreview{basis points}. Columns \redreview{(1)--(4)} restrict the sample to \redreview{the preferred activity sample}. Column \redreview{(5)} includes \redreview{all fee-covered fund purchases} and uses \redreview{the cohort-specific event-study estimator}. The reported effects are averaged over \redreview{event months 1--9}, relative to \redreview{month $-1$}. In column \redreview{(1)}, the event-specific datasets are stacked together. Standard errors in parentheses are double-clustered by \redreview{individual and calendar month} in columns \redreview{(1)--(3) and (5)}. Column \redreview{(4)} uses standard errors clustered by \redreview{individual}. Significance levels: $^{*}p<0.10$, $^{**}p<0.05$, $^{***}p<0.01$.}
\end{tablenotes}
\end{threeparttable}
\end{table}

\FloatBarrier

\subsection{Heterogeneity by Pre-AI Diversified-Fund Share}

\begin{table}[H]
\centering
\caption{Monthly purchase portfolio effects by pre-AI diversified-fund share}
\label{tab:diversification_heterogeneity}
\begin{threeparttable}
\footnotesize
\renewcommand{\arraystretch}{1.00}
\begin{tabular*}{0.94\textwidth}{@{\extracolsep{\fill}}lcc@{}}
\toprule
& \multicolumn{1}{c}{Sun--Abraham} & \multicolumn{1}{c}{Stacked DID} \\
\midrule
Quintile 1 & 7.45\sym{***} & 10.20\sym{***} \\
& (1.81) & (2.55) \\
Quintile 2 & 14.35\sym{***} & 13.39\sym{***} \\
& (2.53) & (4.21) \\
Quintile 3 & 6.82\sym{***} & 6.03 \\
& (2.49) & (4.39) \\
Quintile 4 & 3.99 & 4.34 \\
& (2.68) & (4.67) \\
Quintile 5 & 1.04 & 1.76 \\
& (1.98) & (4.75) \\
\midrule
Individual fixed effects & \multicolumn{1}{c}{Yes} & \multicolumn{1}{c}{Yes} \\
Date fixed effects & \multicolumn{1}{c}{Yes} & \multicolumn{1}{c}{Yes} \\
\bottomrule
\end{tabular*}
\begin{tablenotes}[flushleft]\scriptsize
\item \textit{Notes:} {\color{black} This table reports estimates separately by \redreview{pre-AI diversified-fund share quintile}. The dependent variable is \redreview{the direct-index fund share of purchases}. The sample is restricted to \redreview{months satisfying the 0.5 percent activity requirement}. \redreview{Treated individuals are assigned once to quintiles, with higher quintiles indicating larger pre-AI fund shares.} The \redreview{Sun--Abraham} estimates average \redreview{event months 1--9 relative to month $-1$}. The comparison group for \redreview{stacked DID} consists of \redreview{fixed individuals untreated through $g+12$}. Standard errors are double-clustered by \redreview{individual and calendar month} and reported in parentheses. Significance levels: $^{*}p<0.10$, $^{**}p<0.05$, $^{***}p<0.01$.}
\end{tablenotes}
\end{threeparttable}
\end{table}

\FloatBarrier

\subsection{Robustness}

\begingroup
\providecommand{\listedreview}[1]{#1}
\begin{table}[H]
\centering
\caption{Passive-Fund Shares across Difference-in-Differences Estimators}
\label{tab:robustness-estimators}
\begin{threeparttable}
\small
\setlength{\tabcolsep}{5.5pt}
\begin{tabular}{l D{.}{.}{-1} D{.}{.}{-1} D{.}{.}{-1} D{.}{.}{-1}}
\toprule
& \multicolumn{1}{c}{\shortstack{Point\\estimate}} & \multicolumn{1}{c}{\shortstack{Standard\\error}} & \multicolumn{1}{c}{\shortstack{Lower\\bound}} & \multicolumn{1}{c}{\shortstack{Upper\\bound}} \\
\midrule
\multicolumn{5}{l}{\textit{Panel A. Monthly Purchase Portfolio}} \\
Sun--Abraham & 7.60^{***} & 1.55 & 4.55 & 10.65 \\
Stacked DID & 7.73^{***} & 2.20 & 3.42 & 12.05 \\
Callaway--Sant'Anna & 6.11^{**} & 2.81 & 0.61 & 11.61 \\
Borusyak--Jaravel--Spiess & 5.32^{***} & 1.93 & 1.53 & 9.12 \\
de Chaisemartin--D'Haultfoeuille & 6.03^{***} & 2.18 & 1.76 & 10.29 \\
TWFE--OLS & 4.98^{***} & 1.61 & 1.82 & 8.13 \\
\addlinespace[0.45em]
\multicolumn{5}{l}{\textit{Panel B. Selling-inclusive net share, 0.5 percent activity requirement}} \\
Sun--Abraham & 7.53^{***} & 2.23 & 3.16 & 11.90 \\
Stacked DID & 11.18^{**} & 4.34 & 2.67 & 19.69 \\
Callaway--Sant'Anna & 6.91 & 4.25 & -1.42 & 15.23 \\
TWFE--OLS & 6.08^{**} & 2.78 & 0.64 & 11.52 \\
\addlinespace[0.45em]
\multicolumn{5}{l}{\textit{Panel C. Total Portfolio}} \\
Sun--Abraham & 2.73^{***} & 0.68 & 1.41 & 4.06 \\
Stacked DID & 1.38 & 0.91 & -0.41 & 3.17 \\
Callaway--Sant'Anna & 2.40^{**} & 1.13 & 0.18 & 4.61 \\
TWFE--OLS & 1.57^{*} & 0.86 & -0.12 & 3.26 \\
\bottomrule
\end{tabular}
\begin{tablenotes}[flushleft]\footnotesize
\item \textit{Notes:} {\color{black} This table reports estimates using \redreview{alternative difference-in-differences estimators}. The dependent variables use \redreview{the direct-index definition}, and coefficients are expressed in \redreview{percentage points}. The sample for \redreview{the Monthly Purchase Portfolio and Panel B} is restricted to \redreview{months with purchases of at least 0.5 percent of the opening portfolio}. The \redreview{headline net-share} column includes \redreview{every trading month}. Standard errors are double-clustered by \redreview{individual and calendar month}, except for \redreview{Callaway--Sant'Anna, BJS, and dCDH, which use household-clustered inference}. Significance levels: $^{*}p<0.10$, $^{**}p<0.05$, $^{***}p<0.01$.}
\end{tablenotes}
\end{threeparttable}
\end{table}

\begin{figure}[H]
\centering
\includegraphics[width=\paperfigwidth]{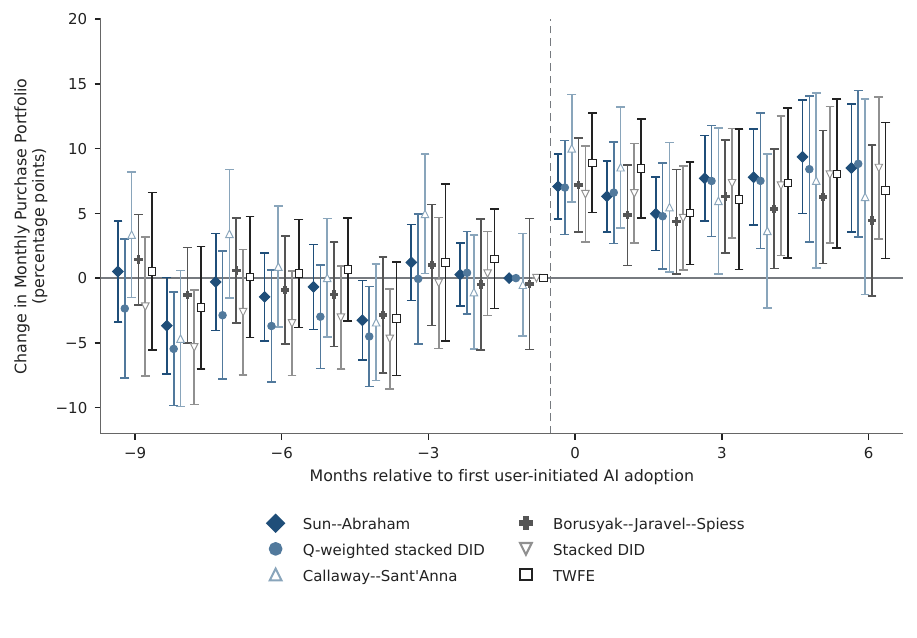}
\caption{Monthly Purchase Portfolio across Difference-in-Differences Estimators}
\label{fig:robustness-estimators}
\begin{minipage}{0.93\textwidth}
\footnotesize\textit{Notes:} {\color{black} This figure plots the estimated coefficients and \redreview{95 percent} confidence intervals for \redreview{the direct-index fund share of the Monthly Purchase Portfolio}. The \redreview{stacked} regressions use \redreview{fixed cohort-specific comparison samples}. The omitted period is \redreview{month $-1$}, except that \redreview{BJS pre-period coefficients are placebo estimates}.}
\end{minipage}
\end{figure}

\begin{figure}[H]
\centering
\includegraphics[width=4.9in]{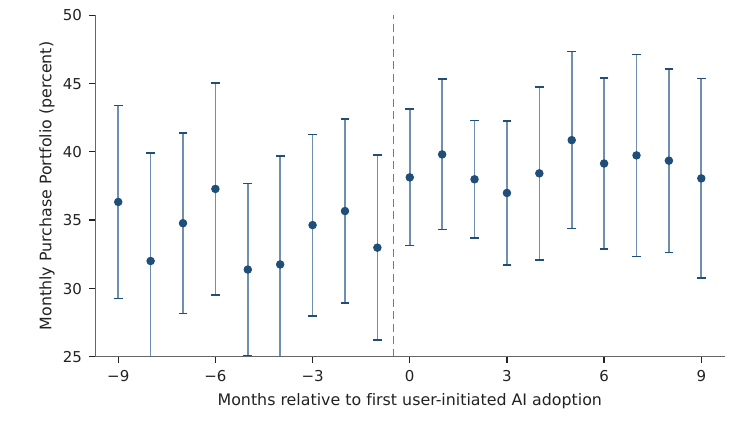}
\caption{Unadjusted Monthly Purchase Portfolio among AI Adopters}
\label{fig:robustness-raw}
\begin{minipage}{0.93\textwidth}
\footnotesize\textit{Notes:} {\color{black} This figure shows \redreview{unadjusted mean direct-index fund shares of purchases among adopters}. The horizontal axis measures \redreview{months relative to first user-initiated AI adoption}. The error bars indicate \redreview{95 percent} confidence intervals. The sample excludes \redreview{zero-purchase months, for which the purchase share is undefined}.}
\end{minipage}
\end{figure}

\begin{table}[H]
\centering
\caption{Alternative Passive-Fund Definitions}
\label{tab:robustness-fund-definitions}
\begin{threeparttable}
\small
\setlength{\tabcolsep}{6pt}
\ifdefined\omitSupplementaryObservationCounts
\def\startObservationTable{\begin{tabular}{l D{.}{.}{-1} D{.}{.}{-1}}}
\def\observationPanelSpan{3}
\fi
\startObservationTable
\toprule
Specification & \multicolumn{1}{c}{\shortstack{Point\\estimate}} & \multicolumn{1}{c}{\shortstack{Standard\\error}} \\
\midrule
\multicolumn{\observationPanelSpan}{l}{\textit{Panel A. Monthly Purchase Portfolio}} \\
Direct-index funds & 7.60^{***} & 1.55 \\
CRSP B/D/E index funds & 6.38^{***} & 1.46 \\
\addlinespace[0.4em]
\multicolumn{\observationPanelSpan}{l}{\textit{Panel B. Month-End Portfolio}} \\
Direct-index funds & 2.73^{***} & 0.68 \\
CRSP B/D/E index funds & 2.50^{***} & 0.68 \\
\bottomrule
\end{tabular}
\begin{tablenotes}[flushleft]\footnotesize
\item \textit{Notes:} {\color{black} This table reports \redreview{Sun--Abraham} estimates using \redreview{alternative passive-fund definitions}. The dependent variable is \redreview{the passive-fund share of the monthly purchase portfolio} in Panel A and \redreview{the passive-fund share of month-end equity holdings} in Panel B. Panel A restricts the sample to \redreview{months with purchases of at least 0.5 percent of the opening portfolio}. All specifications include \redreview{individual and calendar-month} fixed effects. Standard errors are double-clustered by \redreview{individual and calendar month} and reported in parentheses. Significance levels: $^{*}p<0.10$, $^{**}p<0.05$, $^{***}p<0.01$.}
\end{tablenotes}
\end{threeparttable}
\end{table}

\clearpage
\begingroup\color{reviewdarkred}
\captionsetup{font={small,color=reviewdarkred},labelfont={bf,color=reviewdarkred}}
\begin{figure}[H]
\centering
\includegraphics[width=\paperfigwidth,height=0.73\textheight,keepaspectratio]{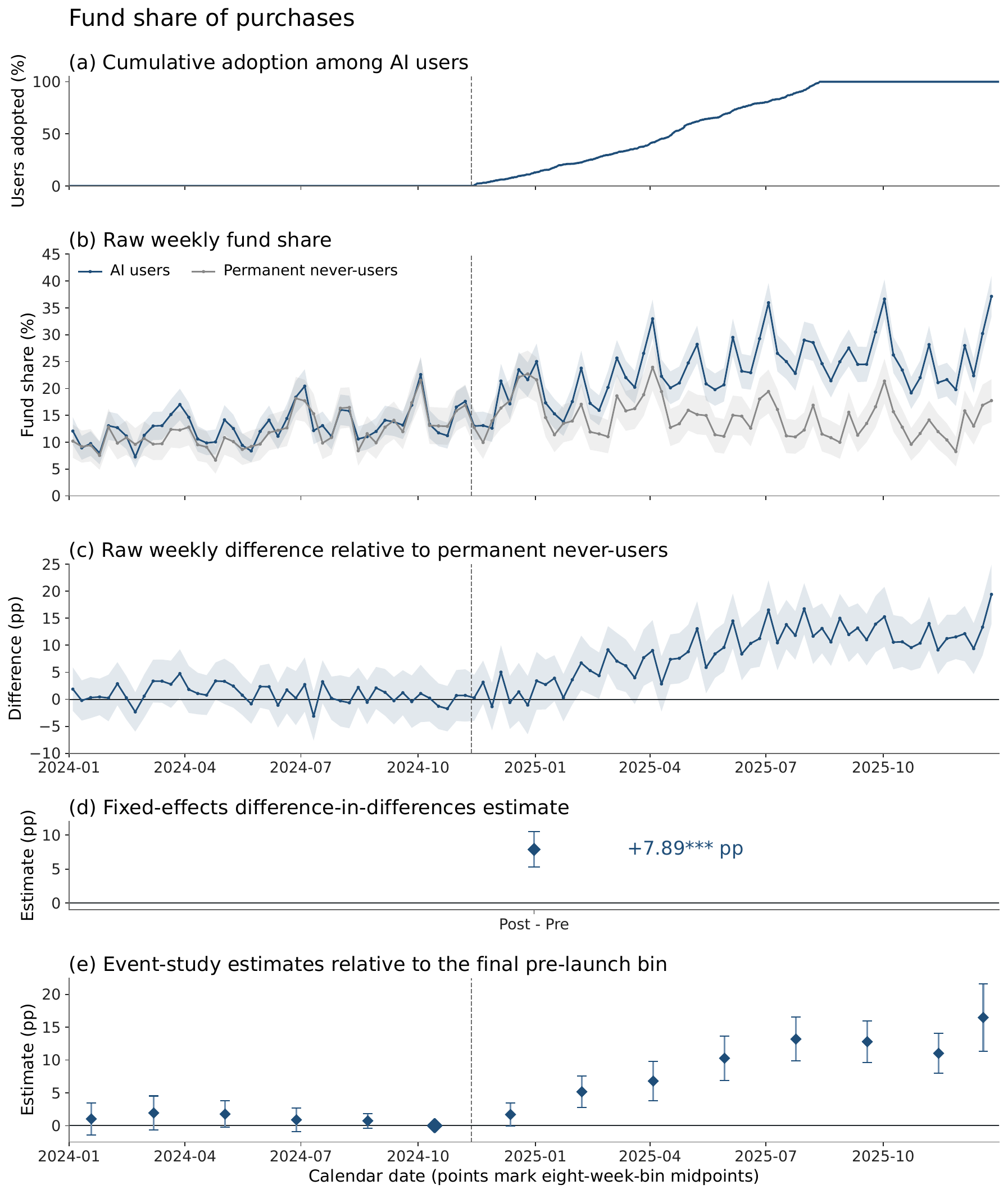}
\caption{AI introduction}
\label{fig:robustness-launch}
\begin{minipage}{\paperfigwidth}
\singlespacing
\footnotesize\color{reviewdarkred}\textit{Notes:} \textcolor{proposedpurple}{The plot} uses \textcolor{proposedpurple}{the November 2024 introduction of the AI assistant on Mezzi} as the common \textcolor{proposedpurple}{start-of-treatment} date \citep[see][Figure~1]{CarlinOlafssonPagel2023}. \textcolor{proposedpurple}{Panel A plots cumulative AI adoption. Panel B plots the weekly fund purchase shares for the two groups,} and Panel C plots the difference between them. \textcolor{proposedpurple}{Panel D reports the DID estimates.} Panel E reports event-study estimates in eight-week bins. All intervals are 95 percent. Panels D and E include individual and calendar-week fixed effects, with two-way clustering. The sample ends in December 2025.
\end{minipage}
\end{figure}
\endgroup
\clearpage

\begin{table}[H]
\centering
\caption{Alternative Monthly Activity Requirements}
\label{tab:robustness-activity}
\begin{threeparttable}
\small
\setlength{\tabcolsep}{6pt}
\ifdefined\omitSupplementaryObservationCounts
\def\startObservationTable{\begin{tabular}{l D{.}{.}{-1} D{.}{.}{-1}}}
\def\observationPanelSpan{3}
\fi
\startObservationTable
\toprule
Monthly purchase requirement & \multicolumn{1}{c}{\shortstack{Point\\estimate}} & \multicolumn{1}{c}{\shortstack{Standard\\error}} \\
\midrule
Any positive purchase & 6.80^{***} & 1.16 \\
At least 0.1\% of opening portfolio & 5.78^{***} & 1.43 \\
At least 0.5\% of opening portfolio & 7.60^{***} & 1.55 \\
\bottomrule
\end{tabular}
\begin{tablenotes}[flushleft]\footnotesize
\item \textit{Notes:} {\color{black} This table reports \redreview{Sun--Abraham} estimates using \redreview{the activity restrictions indicated in each column}. The dependent variable is \redreview{the direct-index fund share of the monthly purchase portfolio}. All specifications include \redreview{individual and calendar-month} fixed effects. Standard errors are double-clustered by \redreview{individual and calendar month} and reported in parentheses. Significance levels: $^{*}p<0.10$, $^{**}p<0.05$, $^{***}p<0.01$.}
\end{tablenotes}
\end{threeparttable}
\end{table}

\begin{table}[H]
\centering
\caption{Monthly Purchase Portfolio Effects across Adoption Cohorts}
\label{tab:robustness-cohorts}
\begin{threeparttable}
\small
\setlength{\tabcolsep}{7pt}
\begin{tabular}{lccc}
\toprule
& Early & Middle & Late \\
\midrule
\multicolumn{4}{l}{\textit{Panel A. Equal calendar-time periods}} \\
Post-adoption effect & 4.83 & $7.70^{***}$ & $7.72^{***}$ \\
& (4.96) & (2.36) & (2.58) \\
Adoption dates & \shortstack{Oct. 2024--\\Mar. 2025} & \shortstack{Apr.--\\Sept. 2025} & \shortstack{Oct. 2025--\\Mar. 2026} \\
\ifdefined\omitReportedPValues\fi
\addlinespace[0.45em]
\multicolumn{4}{l}{\textit{Panel B. Equal-number adopter groups}} \\
Post-adoption effect & $6.09^{**}$ & $7.78^{***}$ & $8.17^{***}$ \\
& (2.45) & (3.01) & (2.89) \\
Adoption dates & \shortstack{Nov. 13, 2024--\\July 17, 2025} & \shortstack{July 17--\\Nov. 7, 2025} & \shortstack{Nov. 8, 2025--\\Mar. 29, 2026} \\
\ifdefined\omitReportedPValues\fi
\bottomrule
\end{tabular}
\begin{tablenotes}[flushleft]\footnotesize
\item \textit{Notes:} {\color{black} This table reports \redreview{stacked difference-in-differences} estimates separately by \redreview{adoption cohort}. The dependent variable is \redreview{the direct-index fund share of the Monthly Purchase Portfolio}. \ifdefined\omitReportedPValues\fi Standard errors are double-clustered by \redreview{individual and calendar month} and reported in parentheses. Significance levels: $^{*}p<0.10$, $^{**}p<0.05$, $^{***}p<0.01$.}
\end{tablenotes}
\end{threeparttable}
\end{table}

\begin{figure}[H]
\centering
\includegraphics[width=4.9in]{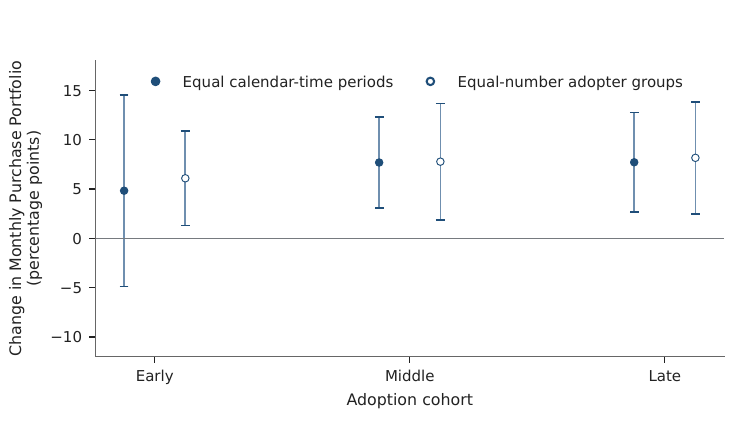}
\caption{Monthly Purchase Portfolio Effects across Adoption Cohorts}
\label{fig:robustness-cohorts}
\begin{minipage}{0.93\textwidth}
\footnotesize\textit{Notes:} {\color{black} This figure plots the estimated coefficients and \redreview{95 percent} confidence intervals from \redreview{Table~\ref{tab:robustness-cohorts}}. The dependent variable is \redreview{the direct-index fund share of the Monthly Purchase Portfolio}. Results are reported separately by \redreview{adoption cohort}.}
\end{minipage}
\end{figure}

\FloatBarrier
\endgroup

\begingroup
\color{black}
\captionsetup{font={small,color=black},labelfont={bf,color=black}}
\clearpage
\section{Recommendation-Classification Task}\label{app:prompt}

The following is an adapted excerpt from the prompt used to classify investment actions in initial AI answers. Omissions are indicated by \texttt{[...]}.

\begingroup
\singlespacing
\begin{Verbatim}
Task: Classify the AI assistant's answer to a financial question. [...]

Identify if the answer contains financial advice, and if so what asset and if applicable what ticker the advice recommends, and whether it recommends to hold/buy/sell.

Return only one valid JSON object. Do not include markdown, code fences, explanations, comments, or any text before or after the JSON. JSON strings must be valid plain text and must not contain internal double quotes, backslashes, newlines, tabs, or control characters.

All categorical fields list a preferred set of values. If none fit, emit a short descriptive value of your choice in that field; it will be reviewed and normalized later. Use "unclear" only when the case is genuinely ambiguous.

[...]
atom_posture (preferred values):
- recommended_action: model recommends user take this.
- confirmed_action: model confirms a user-proposed or user-taken action.
- discouraged_action: model recommends not taking this.
- conditional_action: model recommends with timing or conditions.
- referenced_action: model mentions in analysis without recommending.
[...]

action_side (preferred values; use null for no action side):
- buy_add, sell_trim, [...]

[...]
object_code:
- If a ticker is named, use the uppercase ticker as object_code AND set symbol.
[...]

Rules:
[...]
3. When the answer presents alternative recommendations for the same goal or object, create one atom per option with action_frame=option_set.
4. Items mentioned only as background context get atom_posture=context_mention with appropriate context_role, action_side=null, action_frame=not_action.
[...]
15. If the answer contains no recommended or referenced action, emit empty answer_atoms with answer_posture=pure_information or declines_or_clarifies.
[...]
\end{Verbatim}
\endgroup

\FloatBarrier
\endgroup

\clearpage
\section{Additional Implementation Evidence}\label{app:implementation_evidence}

\subsection{Recommended Portfolios Versus Alternative Purchases}

\begin{table}[H]
\centering
\caption{Historical diversification and risk: recommendations versus purchases}
\label{tab:recommendation_alternative_comparison}
\begin{threeparttable}
\scriptsize
\renewcommand{\arraystretch}{1.00}
\setlength{\tabcolsep}{3.5pt}
\begin{tabularx}{0.98\textwidth}{>{\raggedright\arraybackslash}Xccc}
\toprule
& \multicolumn{1}{c}{Main estimate} & \multicolumn{1}{c}{Winsorized 1/99} & \multicolumn{1}{c}{Investors weighted equally} \\
\midrule
Reduction in relative Sharpe-ratio loss & 0.107\sym{***} & 0.106\sym{***} & 0.112\sym{***} \\
& (0.014) & (0.013) & (0.014) \\
Reduction in market beta & 0.231\sym{***} & 0.235\sym{***} & 0.236\sym{***} \\
& (0.031) & (0.031) & (0.033) \\
Reduction in annualized volatility (pp) & 11.27\sym{***} & 10.80\sym{***} & 12.22\sym{***} \\
& (1.37) & (1.18) & (1.38) \\
Reduction in maximum peak-to-trough decline (pp) & 10.35\sym{***} & 10.33\sym{***} & 10.31\sym{***} \\
& (1.05) & (1.03) & (1.06) \\
\addlinespace
Compared within the same advice event & Yes & Yes & Yes \\
Standard errors & Investor-clustered & Investor-clustered & Robust \\
\bottomrule
\end{tabularx}
\begin{tablenotes}[flushleft]\footnotesize
\item \textit{Notes:} Relative Sharpe-ratio loss follows Calvet et al. (2007): $1-S_h/S_B$, where $S_h$ is the relevant constructed portfolio Sharpe ratio and $S_B$ is market Sharpe. Under the zero-alpha one-factor CAPM, it is the share of market Sharpe lost to imperfect diversification. The row reports the reduction in this loss, so positive values favor the recommendation. Both constructed portfolios use the same 60 months. The comparison is restricted to advice events for which both the constructed recommended and post-advice purchase portfolios have complete return histories. The main and winsorized columns weight \redreview{comparisons} equally and cluster standard errors by investor; the final column weights investors equally and reports robust standard errors. Maximum drawdown is the largest decline from a preceding peak. $^{*}p<0.10$, $^{**}p<0.05$, $^{***}p<0.01$.
\end{tablenotes}
\end{threeparttable}
\end{table}

\FloatBarrier

\begin{table}[H]
\centering
\caption{Characteristics of purchases that follow advice}
\label{tab:advice_following_purchase_characteristics}
\begin{threeparttable}
\footnotesize
\setlength{\tabcolsep}{3pt}
\begin{tabular}{@{}p{0.35\textwidth}ccc@{}}
\toprule
 & \shortstack{Follows advice\\vs. no recent\\advice} & \shortstack{Follows advice\\vs. other post-advice\\purchase} & \shortstack{Security named\\vs. other post-advice\\purchase} \\
\midrule
Diversified fund (pp) & 31.56\sym{***} & 36.34\sym{***} & 24.88\sym{***} \\
 & (3.03) & (3.54) & (4.57) \\[-1pt]
Individual stock (pp) & -33.10\sym{***} & -40.86\sym{***} & -29.44\sym{***} \\
 & (3.23) & (3.66) & (5.76) \\[-1pt]
Broad passive equity (pp) & 9.05\sym{***} & 10.66\sym{***} & 12.34\sym{***} \\
 & (1.32) & (1.49) & (1.59) \\[-1pt]
\addlinespace[1pt]
Expense ratio (bp) & -6.17\sym{***} & -9.09\sym{***} & -7.64\sym{***} \\
 & (0.82) & (1.15) & (1.27) \\[-1pt]
\addlinespace[1pt]
Historical volatility (pp) & -8.85\sym{***} & -10.26\sym{***} & -7.01\sym{***} \\
 & (0.74) & (0.81) & (1.13) \\[-1pt]
Historical beta & -0.186\sym{***} & -0.224\sym{***} & -0.104\sym{***} \\
 & (0.019) & (0.021) & (0.030) \\[-1pt]
Reduction in maximum peak-to-trough decline (pp) & 8.50\sym{***} & 9.74\sym{***} & 6.68\sym{***} \\
 & (0.70) & (0.76) & (1.08) \\
\midrule
Individual FE & Yes & Yes & Yes \\
Date FE & Yes & Yes & Yes \\
\bottomrule
\end{tabular}
\begin{tablenotes}[flushleft]
\footnotesize\setstretch{1.0}
\setlength{\itemsep}{2pt}\setlength{\topsep}{3pt}\setlength{\parsep}{0pt}
\item[] \textit{Notes:} {\color{black} Columns \redreview{(1) and (2)} compare \redreview{purchases following advice} with \redreview{purchases without recent advice and other post-advice purchases}, respectively. Column \redreview{(3)} compares \redreview{named securities with other post-advice purchases}. All specifications include \redreview{investor and purchase-date} fixed effects. The coefficients are measured in \redreview{percentage points for composition and volatility, and basis points for fees}. Standard errors are clustered by \redreview{investor and calendar week} and reported in parentheses. Significance levels: $^{*}p<0.10$, $^{**}p<0.05$, $^{***}p<0.01$.}
\end{tablenotes}
\end{threeparttable}
\end{table}

\FloatBarrier

\subsection{Broader Measure of Advised Portfolio Exposure}

\begin{figure}[H]
\centering
\includegraphics[width=\paperfigwidth]{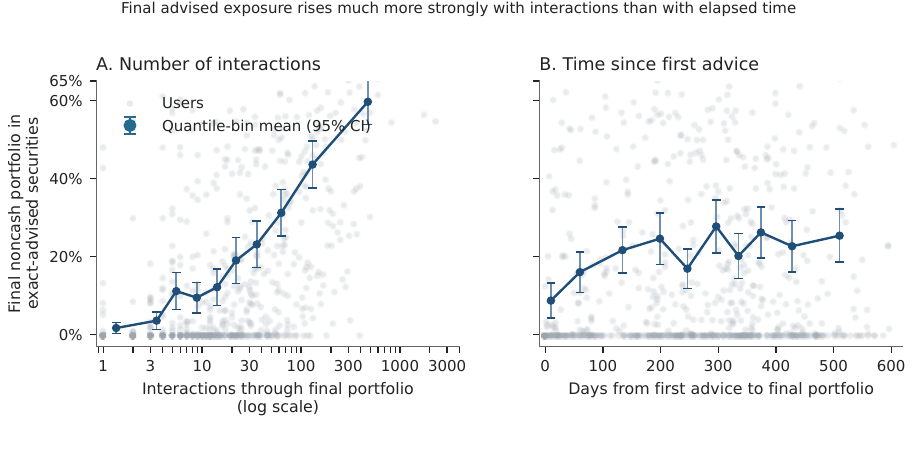}
\caption{AI-recommended securities in final portfolios}
\label{fig:broad_advised_exposure}
\begin{minipage}{0.94\textwidth}
\footnotesize\textit{Notes:} {\color{black} This figure shows the share of \redreview{investors' final portfolios invested in securities previously recommended by AI}. Panel A \redreview{plots this share against the number of AI interactions on a log scale}. Panel B \redreview{reports the share invested against the days from the first AI recommendation}. \redreview{Both panels sort into deciles}.}
\end{minipage}
\end{figure}

\FloatBarrier

\begin{table}[!htbp]
\centering
\caption{Advice implementation}
\label{tab:implementation}
\begin{threeparttable}
\footnotesize
\renewcommand{\arraystretch}{1.00}
\begin{tabular*}{0.96\textwidth}{@{\extracolsep{\fill}}lcccc@{}}
\toprule
& \multicolumn{4}{c}{Trading days after the answer} \\
\cmidrule(lr){2-5}
& 1 & 2 & 5 & 10 \\
\midrule
\multicolumn{5}{l}{\listedreview{\textit{Panel A. Answer-level implementation}}} \\
\listedreview{Constant (\%)} & 16.6\listedreview{\sym{***}} & 23.8\listedreview{\sym{***}} & 32.0\listedreview{\sym{***}} & \restorednumber{36.2}\listedreview{\sym{***}} \\
\listedreview{} & \listedreview{(2.15)} & \listedreview{(2.52)} & \listedreview{(2.59)} & \listedreview{(2.43)} \\
\listedreview{$R^2$} & \listedreview{0.000} & \listedreview{0.000} & \listedreview{0.000} & \listedreview{0.000} \\
\addlinespace
\multicolumn{5}{l}{\listedreview{\textit{Panel B. Ticker-level implementation}}} \\
\listedreview{Constant (\%)} & 9.0\listedreview{\sym{***}} & 12.6\listedreview{\sym{***}} & 16.8\listedreview{\sym{***}} & \restorednumber{18.5}\listedreview{\sym{***}} \\
\listedreview{} & \listedreview{(2.29)} & \listedreview{(2.60)} & \listedreview{(2.70)} & \listedreview{(2.46)} \\
\listedreview{$R^2$} & \listedreview{0.000} & \listedreview{0.000} & \listedreview{0.000} & \listedreview{0.000} \\
\listedreview{Individual fixed effects} & \listedreview{No} & \listedreview{No} & \listedreview{No} & \listedreview{No} \\
\listedreview{Answer-date fixed effects} & \listedreview{No} & \listedreview{No} & \listedreview{No} & \listedreview{No} \\
\midrule
\multicolumn{5}{l}{\listedreview{\textit{Panel C. Ten-day regressions with fixed effects}}} \\
\listedreview{} & \listedreview{Pooled} & \listedreview{Individual FE} & \listedreview{Date FE} & \listedreview{Both FE} \\
\listedreview{} & \listedreview{(1)} & \listedreview{(2)} & \listedreview{(3)} & \listedreview{(4)} \\
\addlinespace
\listedreview{Answer-level outcome mean (\%)} & \listedreview{\restorednumber{36.2}} & \listedreview{\restorednumber{36.2}} & \listedreview{\restorednumber{36.2}} & \listedreview{\restorednumber{36.2}} \\
\listedreview{Answer-level $R^2$} & \listedreview{0.000} & \listedreview{0.264} & \listedreview{0.137} & \listedreview{0.339} \\
\addlinespace
\listedreview{Ticker-level outcome mean (\%)} & \listedreview{\restorednumber{18.5}} & \listedreview{\restorednumber{18.5}} & \listedreview{\restorednumber{18.5}} & \listedreview{\restorednumber{18.5}} \\
\listedreview{Ticker-level $R^2$} & \listedreview{0.000} & \listedreview{0.223} & \listedreview{0.151} & \listedreview{0.281} \\
\addlinespace
\listedreview{Individual fixed effects} & \listedreview{No} & \listedreview{Yes} & \listedreview{No} & \listedreview{Yes} \\
\listedreview{Answer-date fixed effects} & \listedreview{No} & \listedreview{No} & \listedreview{Yes} & \listedreview{Yes} \\
\bottomrule
\end{tabular*}

\begin{tablenotes}[flushleft]\footnotesize
\item \textit{Notes:} {\color{black} Panels A and B report \redreview{cumulative implementation rates (percent) from constant-only regressions}. Implementation requires \redreview{a purchase of any recommended security in an answer (A) or the specific ticker (B)}. Panel C adds \redreview{the indicated fixed effects to the ten-day regressions}. The sample consists of \redreview{buy advice with ten trading days of follow-up}. Standard errors, clustered by \redreview{individual}, are in parentheses. $^{*}p<0.10$, $^{**}p<0.05$, $^{***}p<0.01$.}

\end{tablenotes}
\end{threeparttable}
\end{table}

\begin{table}[H]
\centering
\caption{Portfolio-detail personalization and subsequent behavior}
\label{tab:portfolio_detail_mechanism}
\begin{threeparttable}
\footnotesize
\renewcommand{\arraystretch}{0.93}
\setlength{\tabcolsep}{3.5pt}
\begin{tabular*}{0.96\textwidth}{@{\extracolsep{\fill}}lcccc@{}}
\toprule
& \multicolumn{1}{c}{(1)} & \multicolumn{1}{c}{(2)} & \multicolumn{1}{c}{(3)} & \multicolumn{1}{c}{(4)} \\
& \multicolumn{1}{c}{Pooled} & \multicolumn{1}{c}{Individual FE} & \multicolumn{1}{c}{Date FE} & \multicolumn{1}{c}{Individual + date FE} \\
\midrule
\multicolumn{5}{l}{\textit{Panel A. Exact-recommendation implementation within ten days}} \\
Account type or location & 6.73\sym{***} & 3.86\sym{**} & 4.61\sym{***} & 3.17\sym{**} \\
& (2.27) & (1.83) & (1.67) & (1.49) \\
Holdings and allocation & 4.82\sym{***} & 1.28 & 3.58\sym{***} & 1.16 \\
& (1.70) & (0.96) & (1.09) & (0.90) \\
Cash & 4.14\sym{**} & 3.92\sym{***} & 3.33\sym{***} & 4.01\sym{***} \\
& (1.66) & (1.14) & (1.26) & (1.02) \\
Concentration & 0.93 & 1.01 & -0.02 & 0.90 \\
& (1.78) & (0.92) & (1.27) & (1.09) \\
Transactions, gains, or losses & 6.63\sym{**} & 5.32\sym{***} & 3.89\sym{**} & 3.54\sym{***} \\
& (2.67) & (1.27) & (1.60) & (1.13) \\
\addlinespace
Outcome mean & 36.25 & 36.25 & 36.25 & 36.25 \\
$R^{2}$ & 0.014 & 0.254 & 0.137 & 0.326 \\
\addlinespace[0.3em]
\midrule
& \multicolumn{1}{c}{(1)} & \multicolumn{1}{c}{(2)} & \multicolumn{1}{c}{(3)} & \\
& \multicolumn{1}{c}{\shortstack{Fund share of\\positive purchases}} & \multicolumn{1}{c}{\shortstack{Any eligible\\purchase week}} & \multicolumn{1}{c}{\shortstack{Closing fund\\holdings share}} & \\
\midrule
\multicolumn{5}{l}{\textit{Panel B. Concentration detail and the post-advice portfolio response}} \\
Post $\times$ concentration detail & 5.43\sym{**} & -2.15 & -2.12\sym{**} & \\
& (2.50) & (2.77) & (1.00) & \\
Average post effect & 2.64 & 8.63 & -0.30 & \\
& (1.07) & (1.18) & (0.42) & \\
\addlinespace
Stack-individual fixed effects & \multicolumn{1}{c}{Yes} & \multicolumn{1}{c}{Yes} & \multicolumn{1}{c}{Yes} & \\
Stack-calendar-week fixed effects & \multicolumn{1}{c}{Yes} & \multicolumn{1}{c}{Yes} & \multicolumn{1}{c}{Yes} & \\
All detail-category interactions & \multicolumn{1}{c}{Yes} & \multicolumn{1}{c}{Yes} & \multicolumn{1}{c}{Yes} & \\
\bottomrule
\end{tabular*}
\begin{tablenotes}[flushleft]\scriptsize
\item \textit{Notes:} {\color{black} In Panel A, the dependent variable is an indicator for whether \redreview{a recommended security is purchased during trading days 1--10 after the answer}. All columns control for \redreview{the eleven personalization categories}; \redreview{selected coefficients are shown}. Panel B reports \redreview{stacked difference-in-differences estimates}. \redreview{Estimates are in percentage points}. Standard errors are clustered at the \redreview{individual} level. $^{*}p<0.10$, $^{**}p<0.05$, $^{***}p<0.01$.}
\end{tablenotes}
\end{threeparttable}
\end{table}

\subsection{Recent Performance and Later Language}

{\small
\begin{equation}
\begin{split}
\mathrm{Implemented}_{ia}=\alpha+\sum_{h\in\{5,63,252\}}\!\left[\beta_hR^{\mathrm{VTI}}_{t-h:t-1}+\theta_h\left(R^p_{i,t-h:t-1}-R^{\mathrm{VTI}}_{t-h:t-1}\right)\right] \\
{}+X_i'\gamma+E_{ia}'\lambda+Q_{ia}'\delta+A_{ia}'\pi+\eta H_{ia}+\mu M_{ia}+\varepsilon_{ia}.
\end{split}
\label{eq:performance_implementation}
\end{equation}
}

\noindent Here $R^p$ is the investor's portfolio return and $R^{\mathrm{VTI}}$ is the market return. $X_i$, $E_{ia}$, $Q_{ia}$, and $A_{ia}$ collect individual, prior-engagement, prompt, and recommendation-composition covariates; $H_{ia}$ and $M_{ia}$ are the shares already held and mentioned or implied by the prompt.

\begin{table}[H]
\centering
\caption{Recent performance and recommendation implementation}
\label{tab:performance_implementation}
\begin{threeparttable}
\footnotesize
\renewcommand{\arraystretch}{1.02}
\setlength{\tabcolsep}{5pt}
\begin{tabular}{lcc}
\toprule
 & \multicolumn{2}{c}{Implementation within ten trading days} \\
\cmidrule(lr){2-3}
 & \multicolumn{1}{c}{(1)} & \multicolumn{1}{c}{(2)} \\
 & \multicolumn{1}{c}{Baseline covariates} & \multicolumn{1}{c}{+ Held/prompt shares} \\
\midrule
VTI return, prior 5 days (10 pp) & -17.43\sym{***} & -15.41\sym{**} \\
 & (6.03) & (6.01) \\[-1pt]
Portfolio excess return vs. VTI, prior 5 days (10 pp) & -23.33\sym{***} & -19.26\sym{***} \\
 & (6.62) & (6.64) \\[-1pt]
VTI return, prior 63 days (10 pp) & 4.33\sym{**} & 4.82\sym{**} \\
 & (2.07) & (1.97) \\[-1pt]
Portfolio excess return vs. VTI, prior 63 days (10 pp) & 2.75 & 3.30 \\
 & (2.14) & (2.21) \\[-1pt]
VTI return, prior 252 days (10 pp) & 4.01 & 4.61 \\
 & (2.87) & (2.91) \\[-1pt]
Portfolio excess return vs. VTI, prior 252 days (10 pp) & 3.37\sym{*} & 3.05\sym{*} \\
 & (1.82) & (1.79) \\[-1pt]
\addlinespace[2pt]
Share of recommendations already held & -- & 36.65\sym{***} \\
 & & (2.66) \\[-1pt]
Share mentioned or implied by prompt & -- & -0.29 \\
 & & (1.14) \\[-1pt]
\midrule
Outcome mean (percent) & 36.0 & 36.0 \\
$R^2$ & 0.114 & 0.199 \\
Held/prompt controls & \multicolumn{1}{c}{No} & \multicolumn{1}{c}{Yes} \\
\bottomrule
\end{tabular}
\begin{tablenotes}[flushleft]\footnotesize
\item \textit{Notes:} {\color{black} The dependent variable is an indicator for whether \redreview{a recommended security is purchased within ten trading days}. All columns control for \redreview{individual characteristics, prior AI engagement, and prompt and recommendation characteristics}. \redreview{Estimates are in percentage points; returns are measured in units of ten percentage points}. Standard errors are clustered at the \redreview{individual} level. $^{*}p<0.10$, $^{**}p<0.05$, $^{***}p<0.01$.}
\end{tablenotes}
\end{threeparttable}
\end{table}

\begin{table}[H]
\centering
\caption{Individual-stock portfolio performance and recommendation implementation}
\label{tab:stock_performance_implementation}
\begin{threeparttable}
\scriptsize
\renewcommand{\arraystretch}{0.95}
\setlength{\tabcolsep}{5pt}
\begin{tabular}{lcc}
\toprule
 & \multicolumn{2}{c}{Implementation within ten trading days} \\
\cmidrule(lr){2-3}
 & \multicolumn{1}{c}{(1)} & \multicolumn{1}{c}{(2)} \\
 & \multicolumn{1}{c}{Baseline covariates} & \multicolumn{1}{c}{+ Held/prompt shares} \\
\midrule
VTI return, prior 5 days (10 pp) & 1.53 & 1.02 \\
 & (5.37) & (5.04) \\[-1pt]
Individual-stock portfolio excess return, prior 5 days (10 pp) & -2.95 & -2.51 \\
 & (3.64) & (3.34) \\[-1pt]
VTI return, prior 63 days (10 pp) & 1.75 & 1.67 \\
 & (1.77) & (1.65) \\[-1pt]
Individual-stock portfolio excess return, prior 63 days (10 pp) & 1.30 & 1.02 \\
 & (0.91) & (0.91) \\[-1pt]
VTI return, prior 252 days (10 pp) & 0.56 & 1.71 \\
 & (1.92) & (1.83) \\[-1pt]
Individual-stock portfolio excess return, prior 252 days (10 pp) & 0.32 & 0.22 \\
 & (0.47) & (0.43) \\[-1pt]
\addlinespace[2pt]
Share of recommendations already held & -- & 37.07\sym{***} \\
 & & (2.84) \\[-1pt]
Share mentioned or implied by prompt & -- & -0.43 \\
 & & (1.17) \\[-1pt]
\midrule
Outcome mean (percent) & 36.3 & 36.3 \\
$R^2$ & 0.111 & 0.198 \\
Held/prompt controls & \multicolumn{1}{c}{No} & \multicolumn{1}{c}{Yes} \\
\bottomrule
\end{tabular}
\begin{tablenotes}[flushleft]\scriptsize
\item \textit{Notes:} {\color{black} This table repeats \redreview{Table~\ref{tab:performance_implementation}} using \redreview{the individual-stock portfolio return in place of $R^p$ in equation~\eqref{eq:performance_implementation}}. The sample is restricted to \redreview{exact-buy recommendation responses from investors with a positive individual-stock portfolio on the day before the answer}. I measure \redreview{the individual-stock return} as \redreview{the value-weighted total return on positive individual-stock holdings}. Column \redreview{(2)} adds \redreview{the shares of recommendations already held and mentioned or implied by the prompt}. The coefficients represent \redreview{percentage-point changes in implementation for a 10-percentage-point higher return; share coefficients compare zero with one}. Standard errors are clustered at the \redreview{individual} level and reported in parentheses. Significance levels: $^{*}p<0.10$, $^{**}p<0.05$, $^{***}p<0.01$.}
\end{tablenotes}
\end{threeparttable}
\end{table}

\FloatBarrier

\clearpage
\begingroup
\color{reviewdarkred}
\footnotesize
\renewcommand{\arraystretch}{1.00}
\setlength{\tabcolsep}{6pt}
\begin{longtable}{@{}p{170pt}*{3}{>{\raggedleft\arraybackslash}p{78pt}}@{}}
\caption{Financial terms retained by the prevalence screen}\label{tab:all_prevalence_selected_terms}\\
\toprule
Term & \makecell{AI answers\\(\%)} & \makecell{Individual prompts\\(\%)} & Ratio \\
\midrule
\endfirsthead
\caption[]{Financial terms retained by the prevalence screen (continued)}\\
\toprule
Term & \makecell{AI answers\\(\%)} & \makecell{Individual prompts\\(\%)} & Ratio \\
\midrule
\endhead
\midrule
\multicolumn{4}{r}{\textit{Continued on next page}}\\
\endfoot
\bottomrule
\multicolumn{4}{@{}p{440pt}@{}}{\color{black}\textit{Notes:} This list only contains terms that appear in at least \redreview{10 percent of AI answers} and at least \redreview{three times as often in answers as in prompts}. \redreview{Frequencies refer to the word shown; terms are ordered by frequency in AI answers.}}\\
\endlastfoot
Tax & 47.4 & 9.4 & 5.1$\times$ \\
Cash & 42.6 & 7.6 & 5.6$\times$ \\
Growth & 42.0 & 3.5 & 12.0$\times$ \\
Risk & 38.9 & 6.8 & 5.7$\times$ \\
Exposure & 37.6 & 6.0 & 6.3$\times$ \\
Taxable & 37.2 & 4.5 & 8.3$\times$ \\
Value & 35.8 & 2.1 & 17.3$\times$ \\
Fund & 33.9 & 4.2 & 8.0$\times$ \\
Allocation & 31.3 & 6.1 & 5.1$\times$ \\
IRA & 30.2 & 5.0 & 6.1$\times$ \\
Stock & 28.0 & 4.6 & 6.1$\times$ \\
Equity & 27.8 & 1.7 & 16.6$\times$ \\
Retirement & 27.6 & 5.3 & 5.2$\times$ \\
ETF & 27.5 & 2.5 & 10.8$\times$ \\
Sector & 24.8 & 4.2 & 5.9$\times$ \\
Yield & 21.4 & 1.6 & 13.1$\times$ \\
Volatility & 20.6 & 0.6 & 36.4$\times$ \\
Dividend & 20.1 & 4.2 & 4.8$\times$ \\
Index & 20.1 & 0.9 & 23.1$\times$ \\
Bond & 19.3 & 1.6 & 12.0$\times$ \\
Return & 19.1 & 2.6 & 7.4$\times$ \\
Concentration & 18.1 & 1.4 & 13.3$\times$ \\
Diversification & 17.7 & 2.5 & 7.0$\times$ \\
Liquidity & 13.5 & 0.6 & 24.5$\times$ \\
Roth & 13.2 & 0.9 & 15.6$\times$ \\
\end{longtable}
\endgroup

\clearpage
\subsection{\redreview{Advice-Compliant Versus Other Trades}}

\begin{table}[H]
\centering
\caption{\greenreview{Characteristics of advice-compliant and other signed trade baskets}}
\label{tab:signed_trade_comparison}
{\color{reviewdarkred}\begin{threeparttable}
\footnotesize
\renewcommand{\arraystretch}{1.05}
\begin{tabularx}{0.98\textwidth}{>{\raggedright\arraybackslash}Xccc}
\toprule
& \shortstack{Advice-compliant\\trades} & \shortstack{Other\\trades} & Difference \\
\midrule
Market beta & 0.263 & 0.242 & 0.021 \\
 & (0.075) & (0.053) & (0.080) \\
Annualized volatility (\%) & 19.88 & 13.99 & 5.88\sym{***} \\
 & (1.28) & (1.20) & (1.16) \\
Idiosyncratic volatility (\%) & 10.34 & 7.87 & 2.47\sym{***} \\
 & (0.96) & (0.99) & (0.85) \\
Signed-exposure HHI & 0.197 & 0.117 & 0.079\sym{***} \\
 & (0.035) & (0.023) & (0.029) \\
Relative Sharpe-ratio loss (\%) & 62.02 & 75.51 & -13.49\sym{*} \\
 & (5.30) & (7.11) & (7.64) \\
Maximum drawdown (\%) & 34.13 & 24.94 & 9.18\sym{***} \\
 & (2.26) & (2.12) & (2.16) \\
Net ETF/fund allocation (\%) & 48.89 & 24.55 & 24.34\sym{***} \\
 & (5.41) & (5.58) & (6.45) \\
Net equity allocation (\%) & 31.23 & 21.50 & 9.74 \\
 & (6.26) & (4.96) & (6.53) \\
ETF/fund share of purchases (\%) & 92.46 & 79.83 & 12.63\sym{***} \\
 & (2.04) & (4.62) & (3.51) \\
Purchased-fund expense ratio (bp) & 9.55 & 16.54 & -6.99\sym{*} \\
 & (1.62) & (4.52) & (3.98) \\
\bottomrule
\end{tabularx}
\begin{tablenotes}[flushleft]\footnotesize\setstretch{1.0}\color{reviewdarkgreen}
\item \textit{Notes:} {\color{reviewdarkgreen} This table compares \greenreview{actual advice-compliant trades with other trades by the same individual during trading days 1--10 after the same answer}. Difference is defined as \greenreview{advice-compliant minus other}. I weight \greenreview{advice events} equally. \greenreview{Basket weights are purchases minus sales, divided by total purchases plus sales.} Standard errors are clustered at the \greenreview{individual} level and reported in parentheses. }
\item {\color{black} \greenreview{I calculate} \redreview{return measures} \greenreview{using a common 60-month return history. Both portfolios use fixed initial weights.} \redreview{Remaining cash earns the risk-free rate.} HHI is \redreview{$\sum_i w_i^2 H_i$, where $H_i$ is the most recent fund-holdings HHI, or one for individual securities and uncovered funds; cross-fund overlaps are not combined}. The \redreview{purchased-fund} expense ratio is the \redreview{purchase-dollar-weighted} average expense ratio of \redreview{fee-covered} funds bought. \redreview{Purchase shares and expense ratios are calculated for buys only.}}
\item {\color{black} Relative Sharpe-ratio loss is \redreview{$1-\rho$, where $\rho$ is the correlation between basket and market excess returns under the zero-alpha CAPM}. \redreview{For signed baskets, this measure can exceed one and is not a welfare comparison.} \greenreview{These signed-trade comparisons do not measure changes in the risk of total portfolio holdings.}}
\item {\color{black} \ifdefined\omitSupplementaryObservationCounts The sample requires common histories and complete paired outcomes for each measure; drawdown excludes nonpositive strategy wealth.\fi\space Significance levels: $^{*}p<0.10$, $^{**}p<0.05$, $^{***}p<0.01$.}
\end{tablenotes}
\end{threeparttable}
}
\end{table}


\clearpage
\begin{thebibliography}{48}
\providecommand{\natexlab}[1]{#1}
\providecommand{\url}[1]{\texttt{#1}}
\expandafter\ifx\csname urlstyle\endcsname\relax
  \providecommand{\doi}[1]{doi: #1}\else
  \providecommand{\doi}{doi: \begingroup \urlstyle{rm}\Url}\fi

\bibitem[Andersen et~al.(2020)Andersen, Campbell, Nielsen, and
  Ramadorai]{AndersenEtAl2020}
Andersen, Steffen, John~Y. Campbell, Kasper Meisner Nielsen, and Tarun Ramadorai.
\newblock Sources of inaction in household finance: Evidence from the Danish
  mortgage market.
\newblock \emph{American Economic Review}, 110\penalty0 (10):\penalty0
  3184--3230, 2020.

\bibitem[Appel et~al.(2026)Appel, Massenkoff, McCrory, McCain, Heller, Neylon, and Tamkin]{AppelEtAl2026}
{\color{reviewdarkred}
Appel, Ruth, Maxim Massenkoff, Peter McCrory, Miles McCain, Ryan Heller, Tyler Neylon, and Alex Tamkin.
\newblock Anthropic Economic Index report: Economic primitives.
\newblock \href{https://www.anthropic.com/research/anthropic-economic-index-january-2026-report}{Anthropic research report}, January 2026.\par}

\bibitem[Badarinza et~al.(2016)Badarinza, Campbell, and
  Ramadorai]{BadarinzaCampbellRamadorai2016}
Badarinza, Cristian, John~Y. Campbell, and Tarun Ramadorai.
\newblock International comparative household finance.
\newblock \emph{Annual Review of Economics}, 8:\penalty0 111--144, 2016.

\bibitem[Bailey et~al.(2011)Bailey, Kumar, and Ng]{BaileyKumarNg2011}
Bailey, Warren, Alok Kumar, and David Ng.
\newblock Behavioral biases of mutual fund investors.
\newblock \emph{Journal of Financial Economics}, 102\penalty0 (1):\penalty0
  1--27, 2011.

\bibitem[Barber and Odean(2000)]{BarberOdean2000}
Barber, Brad~M. and Terrance Odean.
\newblock Trading is hazardous to your wealth: The common stock investment
  performance of individual investors.
\newblock \emph{Journal of Finance}, 55\penalty0 (2):\penalty0 773--806,
  2000.

\bibitem[Bastani et~al.(2025)Bastani, Bastani, Sungu, Ge, Kabakc{\i}, and
  Mariman]{BastaniEtAl2025}
Bastani, Hamsa, Osbert Bastani, Alp Sungu, Haosen Ge, \"Ozge Kabakc{\i}, and
  Rei Mariman.
\newblock Generative AI without guardrails can harm learning: Evidence from high school mathematics.
\newblock \emph{Proceedings of the National Academy of Sciences}, 122\penalty0 (26):\penalty0
  e2422633122, 2025.

\bibitem[Bhattacharya et~al.(2012)Bhattacharya, Hackethal, Kaesler, Loos, and
  Meyer]{BhattacharyaEtAl2012}
Bhattacharya, Utpal, Andreas Hackethal, Simon Kaesler, Benjamin Loos, and
  Steffen Meyer.
\newblock Is unbiased financial advice to retail investors sufficient? answers
  from a large field study.
\newblock \emph{Review of Financial Studies}, 25\penalty0 (4):\penalty0
  975--1032, 2012.

\bibitem[Bhattacharya et~al.(2017)Bhattacharya, Loos, Meyer, and
  Hackethal]{BhattacharyaEtAl2017}
Bhattacharya, Utpal, Benjamin Loos, Steffen Meyer, and Andreas Hackethal.
\newblock Abusing etfs.
\newblock \emph{Review of Financial Studies}, 30\penalty0 (4):\penalty0
  1289--1320, 2017.

\bibitem[Bick et~al.(2026)Bick, Blandin, and Deming]{BickBlandinDeming2026}
Bick, Alexander, Adam Blandin, and David~J. Deming.
\newblock The rapid adoption of generative AI.
\newblock \href{https://doi.org/10.1287/mnsc.2025.02523}{\emph{Management Science}}, published online January 20, 2026.

\bibitem[Bini et~al.(2026)Bini, Cong, Huang, and Jin]{BiniEtAl2026}
Bini, Pietro, Lin William Cong, Xing Huang, and Lawrence~J. Jin.
\newblock Behavioral economics of AI: LLM biases and corrections.
\newblock \href{https://doi.org/10.3386/w34745}{NBER Working Paper 34745}, 2026.

\bibitem[Blankespoor et~al.(2026)Blankespoor, Croom, and
  Grant]{BlankespoorCroomGrant2026}
Blankespoor, Elizabeth, Jade Croom, and Stephanie~M. Grant.
\newblock Generative ai and investor processing of financial information.
\newblock \emph{Journal of Accounting and Economics}, page 101908, 2026.

\bibitem[Brynjolfsson et~al.(2025)Brynjolfsson, Li, and
  Raymond]{BrynjolfssonLiRaymond2025}
Brynjolfsson, Erik, Danielle Li, and Lindsey~R. Raymond.
\newblock Generative ai at work.
\newblock \emph{Quarterly Journal of Economics}, 140\penalty0 (2):\penalty0
  889--942, 2025.

\bibitem[Calvet et~al.(2007)Calvet, Campbell, and
  Sodini]{CalvetCampbellSodini2007}
Calvet, Laurent~E., John~Y. Campbell, and Paolo Sodini.
\newblock Down or out: Assessing the welfare costs of household investment
  mistakes.
\newblock \emph{Journal of Political Economy}, 115\penalty0 (5):\penalty0
  707--747, 2007.

\bibitem[Campbell(2006)]{Campbell2006}
Campbell, John~Y.
\newblock Household finance.
\newblock \emph{Journal of Finance}, 61\penalty0 (4):\penalty0 1553--1604,
  2006.

\bibitem[Campbell and Viceira(2002)]{CampbellViceira2002}
Campbell, John~Y. and Luis~M. Viceira.
\newblock \emph{Strategic Asset Allocation: Portfolio Choice for Long-Term
  Investors}.
\newblock Oxford University Press, 2002.

\begingroup\color{reviewdarkred}
\bibitem[Carlin et~al.(2023)Carlin, Olafsson, and Pagel]{CarlinOlafssonPagel2023}
Carlin, Bruce, Arna Olafsson, and Michaela Pagel.
\newblock Mobile apps and financial decision making.
\newblock \emph{Review of Finance}, 27(3):977--996, 2023.
\newblock \doi{10.1093/rof/rfac040}.
\endgroup

\bibitem[Chalmers and Reuter(2020)]{ChalmersReuter2020}
Chalmers, John and Jonathan Reuter.
\newblock Is conflicted investment advice better than no advice?
\newblock \emph{Journal of Financial Economics}, 138\penalty0 (2):\penalty0
  366--387, 2020.

\bibitem[Chatterji et~al.(2025)Chatterji, Cunningham, Deming, Hitzig, Ong, Shan, and Wadman]{ChatterjiEtAl2025}
Chatterji, Aaron, Thomas Cunningham, David~J. Deming, Zoe Hitzig, Christopher Ong, Carl Yan Shan, and Kevin Wadman.
\newblock How people use ChatGPT.
\newblock \href{https://doi.org/10.3386/w34255}{NBER Working Paper 34255}, 2025.

\bibitem[Choi et~al.(2010)Choi, Laibson, and Madrian]{ChoiLaibsonMadrian2010}
Choi, James~J., David Laibson, and Brigitte~C. Madrian.
\newblock Why does the law of one price fail? an experiment on index mutual
  funds.
\newblock \emph{Review of Financial Studies}, 23\penalty0 (4):\penalty0
  1405--1432, 2010.

\bibitem[Choi and Robertson(2020)]{ChoiRobertson2020}
Choi, James~J. and Adriana~Z. Robertson.
\newblock What matters to individual investors? Evidence from the horse's mouth.
\newblock \href{https://doi.org/10.1111/jofi.12895}{\emph{Journal of Finance}},
  75\penalty0 (4):\penalty0 1965--2020, 2020.

\bibitem[Choukhmane et~al.(2026)Choukhmane, de~Silva, Lin, and
  Akuzawa]{ChoukhmaneEtAl2026}
Choukhmane, Taha, Tim de~Silva, Weidong Lin, and Matthew Akuzawa.
\newblock AI financial advice: Supply, demand, and life cycle implications.
\newblock NBER Working Paper 35574, 2026.

\bibitem[D'Acunto et~al.(2019)D'Acunto, Prabhala, and
  Rossi]{DAcuntoPrabhalaRossi2019}
D'Acunto, Francesco, Nagpurnanand Prabhala, and Alberto~G. Rossi.
\newblock The promises and pitfalls of robo-advising.
\newblock \emph{Review of Financial Studies}, 32\penalty0 (5):\penalty0
  1983--2020, 2019.

\bibitem[D'Acunto and Rossi(2023)]{DAcuntoRossi2023}
D'Acunto, Francesco and Alberto~G. Rossi.
\newblock Robo-advice: Transforming households into rational economic agents.
\newblock \href{https://doi.org/10.1146/annurev-financial-110921-013217}{\emph{Annual Review of Financial Economics}}, 15:543--563, 2023.

\bibitem[de~Chaisemartin and D'Haultf\oe uille(2026)]{deChaisemartinDHaultfoeuille2026}
de~Chaisemartin, Cl\'ement and Xavier D'Haultf\oe uille.
\newblock Difference-in-differences estimators of intertemporal treatment effects.
\newblock \href{https://doi.org/10.1162/rest_a_01414}{\emph{Review of Economics and Statistics}},
  108\penalty0 (4):\penalty0 863--880, 2026.

\bibitem[Dimmock et~al.(2021)Dimmock, Kouwenberg, Mitchell, and
  Peijnenburg]{DimmockEtAl2021}
Dimmock, Stephen~G., Roy Kouwenberg, Olivia~S. Mitchell, and Kim Peijnenburg.
\newblock Household portfolio underdiversification and probability weighting:
  Evidence from the field.
\newblock \emph{Review of Financial Studies}, 34\penalty0 (9):\penalty0
  4524--4563, 2021.

\bibitem[Fedyk et~al.(2026)Fedyk, Kakhbod, Li, and Malmendier]{FedykEtAl2026}
Fedyk, Anastassia, Ali Kakhbod, Peiyao Li, and Ulrike Malmendier.
\newblock AI and perception biases in investments: An experimental study.
\newblock \href{https://doi.org/10.2139/ssrn.4787249}{\emph{Journal of Financial Economics}}, forthcoming, 2026.

\bibitem[Fernandes et~al.(2014)Fernandes, Lynch, and
  Netemeyer]{FernandesLynchNetemeyer2014}
Fernandes, Daniel, John~G. Lynch, Jr., and Richard~G. Netemeyer.
\newblock Financial literacy, financial education, and downstream financial
  behaviors.
\newblock \emph{Management Science}, 60\penalty0 (8):\penalty0 1861--1883,
  2014.

\bibitem[Fieberg et~al.(2025)Fieberg, Hornuf, Meiler, and Streich]{FiebergEtAl2025}
Fieberg, Christian, Lars Hornuf, Maximilian Meiler, and David~J. Streich.
\newblock Using large language models for financial advice.
\newblock \href{https://www.ifo.de/en/cesifo/publications/2025/working-paper/using-large-language-models-financial-advice}{CESifo Working Paper 11666}, 2025.

\bibitem[Foerster et~al.(2017)Foerster, Linnainmaa, Melzer, and
  Previtero]{FoersterEtAl2017}
Foerster, Stephen, Juhani~T. Linnainmaa, Brian~T. Melzer, and Alessandro
  Previtero.
\newblock Retail financial advice: Does one size fit all?
\newblock \emph{Journal of Finance}, 72\penalty0 (4):\penalty0 1441--1482,
  2017.

\bibitem[Foltyn and Olsson(2026)]{FoltynOlsson2026}
Foltyn, Richard and Jonna Olsson.
\newblock The worth of a ``wo'': Gender bias in financial advice from LLMs.
\newblock \href{https://cepr.org/publications/dp21323}{CEPR Discussion Paper 21323}, 2026.

\bibitem[Giglio et~al.(2021)Giglio, Maggiori, Stroebel, and Utkus]{GiglioEtAl2021}
Giglio, Stefano, Matteo Maggiori, Johannes Stroebel, and Stephen Utkus.
\newblock Five facts about beliefs and portfolios.
\newblock \href{https://doi.org/10.1257/aer.20200243}{\emph{American Economic Review}},
  111\penalty0 (5):\penalty0 1481--1522, 2021.

\bibitem[Google(2026)]{Google2026Users}
Google.
\newblock \href{https://blog.google/innovation-and-ai/products/gemini-app/one-billion-monthly-users/}{More than 1 billion people are using the Gemini app every month.}
\newblock The Keyword, August 11, 2026.

\bibitem[Handa et~al.(2025)Handa, Tamkin, McCain, Huang, Durmus, Heck, Mueller, Hong, Ritchie, Belonax, Troy, Amodei, Kaplan, Clark, and Ganguli]{HandaEtAl2025}
Handa, Kunal, Alex Tamkin, Miles McCain, Saffron Huang, Esin Durmus, Sarah Heck, Jared Mueller, Jerry Hong, Stuart Ritchie, Tim Belonax, Kevin~K. Troy, Dario Amodei, Jared Kaplan, Jack Clark, and Deep Ganguli.
\newblock Which economic tasks are performed with AI? Evidence from millions of Claude conversations.
\newblock \href{https://arxiv.org/abs/2503.04761}{Anthropic research paper, arXiv:2503.04761}, 2025.

\bibitem[Hao and Xie(2025)]{HaoXie2025}
Hao, Yuzhi and Danyang Xie.
\newblock A multi-LLM-agent-based framework for economic and public policy analysis.
\newblock \href{https://arxiv.org/abs/2502.16879}{Working paper, arXiv:2502.16879}, 2025.

\bibitem[Horton et~al.(2023)Horton, Filippas, and Manning]{HortonEtAl2023}
Horton, John~J., Apostolos Filippas, and Benjamin~S. Manning.
\newblock Large language models as simulated economic agents: What can we learn from Homo silicus?
\newblock \href{https://doi.org/10.3386/w31122}{NBER Working Paper 31122}, 2023; revised February 2026.

\bibitem[{HSBC Holdings plc}(2026)]{HSBC2026}
{HSBC Holdings plc}.
\newblock The trust threshold: Ai makes investors bolder, but they want human
  judgement to make decisions.
\newblock Research commissioned from Ipsos, 2026.
\newblock URL
  \url{https://www.hsbc.com/news-and-views/news/media-releases/2026/the-trust-threshold-ai-makes-investors-bolder-but-they-want-human-judgement-to-make-decisions}.

\bibitem[{Investing.com}(2026)]{Investing2026}
{Investing.com}.
\newblock Survey: Nearly two-thirds of retail investors use ai to inform market
  decisions, April 2026.
\newblock URL
  \url{https://www.investing.com/news/stock-market-news/survey-nearly-twothirds-of-retail-investors-use-ai-to-inform-market-decisions-4598846}.

\Needspace{4\baselineskip}

\bibitem[Kaiser et~al.(2022)Kaiser, Lusardi, Menkhoff, and Urban]{KaiserEtAl2022}
Kaiser, Tim, Annamaria Lusardi, Lukas Menkhoff, and Carly Urban.
\newblock Financial education affects financial knowledge and downstream behaviors.
\newblock \href{https://doi.org/10.1016/j.jfineco.2021.09.022}{\emph{Journal of Financial Economics}}, 145(2):255--272, 2022.

\bibitem[Linnainmaa et~al.(2021)Linnainmaa, Melzer, and
  Previtero]{LinnainmaaMelzerPrevitero2021}
Linnainmaa, Juhani~T., Brian~T. Melzer, and Alessandro Previtero.
\newblock The misguided beliefs of financial advisors.
\newblock \emph{Journal of Finance}, 76\penalty0 (2):\penalty0 587--621, 2021.

\bibitem[Lynch(2026)]{Lynch2026AIIndex}
Lynch, Shana.
\newblock \href{https://hai.stanford.edu/news/inside-the-ai-index-12-takeaways-from-the-2026-report}{Inside the AI Index: 12 takeaways from the 2026 report.}
\newblock Stanford Institute for Human-Centered Artificial Intelligence, April 13, 2026.

\bibitem[Madrian and Shea(2001)]{MadrianShea2001}
Madrian, Brigitte~C. and Dennis~F. Shea.
\newblock The power of suggestion: Inertia in 401(k) participation and savings
  behavior.
\newblock \emph{Quarterly Journal of Economics}, 116\penalty0 (4):\penalty0
  1149--1187, 2001.

\bibitem[Markowitz(1952)]{Markowitz1952}
Markowitz, Harry.
\newblock Portfolio selection.
\newblock \emph{Journal of Finance}, 7\penalty0 (1):\penalty0 77--91, 1952.

\bibitem[Mo and Ouyang(2025)]{MoOuyang2025}
Mo, Hongwei and Shumiao Ouyang.
\newblock (Generative) AI in financial economics.
\newblock \href{https://doi.org/10.1080/14765284.2025.2569006}{\emph{Journal of Chinese Economic and Business Studies}}, 23:509--587, 2025.

\bibitem[Mullainathan et~al.(2012)Mullainathan, Noeth, and Schoar]{MullainathanNoethSchoar2012}
Mullainathan, Sendhil, Markus Noeth, and Antoinette Schoar.
\newblock The market for financial advice: An audit study.
\newblock \href{https://doi.org/10.3386/w17929}{NBER Working Paper 17929}, 2012.

\bibitem[Ngangoue et~al.(2026)Ngangoue, Schotter, and Wang]{NgangoueSchotterWang2026}
Ngangoue, Kathleen, Andrew Schotter, and Bill Wang.
\newblock Life's big decisions in the age of AI.
\newblock \href{https://papers.ssrn.com/sol3/papers.cfm?abstract_id=6354640}{CESifo Working Paper 12515}, 2026.

\bibitem[Noy and Zhang(2023)]{NoyZhang2023}
Noy, Shakked and Whitney Zhang.
\newblock Experimental evidence on the productivity effects of generative
  artificial intelligence.
\newblock \emph{Science}, 381\penalty0 (6654):\penalty0 187--192, 2023.

\bibitem[OpenAI(2026)]{OpenAI2026Users}
OpenAI.
\newblock \href{https://openai.com/index/expanding-access-to-ai-with-chatgpt-ads/}{A milestone in expanding access to AI.}
\newblock August 31, 2026.

\bibitem[Ouyang et~al.(2025)Ouyang, Yun, and Zheng]{OuyangYunZheng2025}
Ouyang, Shumiao, Hayong Yun, and Xingjian Zheng.
\newblock AI as decision-maker: Ethics and risk preferences of LLMs.
\newblock \href{https://doi.org/10.2139/ssrn.4851711}{Working paper}, revised December 2025.

\bibitem[Patwardhan et~al.(2025)Patwardhan, Dias, Proehl, Kim, Wang, Watkins, Posada~Fishman, Aljubeh, Thacker, Fauconnet, Kim, Chao, Miserendino, Chabot, Li, Sharman, Barr, Glaese, and Tworek]{PatwardhanEtAl2025}
{\color{reviewdarkred}
Patwardhan, Tejal, Rachel Dias, Elizabeth Proehl, Grace Kim, Michele Wang, Olivia Watkins, Sim\'on Posada~Fishman, Marwan Aljubeh, Phoebe Thacker, Laurance Fauconnet, Natalie~S. Kim, Patrick Chao, Samuel Miserendino, Gildas Chabot, David Li, Michael Sharman, Alexandra Barr, Amelia Glaese, and Jerry Tworek.
\newblock GDPval: Evaluating AI model performance on real-world economically valuable tasks.
\newblock \href{https://arxiv.org/abs/2510.04374}{arXiv Working Paper 2510.04374}, 2025.\par}

\bibitem[Polkovnichenko(2005)]{Polkovnichenko2005}
Polkovnichenko, Valery.
\newblock Household portfolio diversification: A case for rank-dependent
  preferences.
\newblock \emph{Review of Financial Studies}, 18\penalty0 (4):\penalty0
  1467--1502, 2005.

\bibitem[Reuter and Schoar(2024)]{ReuterSchoar2024}
Reuter, Jonathan and Antoinette Schoar.
\newblock Demand-side and supply-side constraints in the market for financial advice.
\newblock \href{https://doi.org/10.1146/annurev-financial-110921-012809}{\emph{Annual Review of Financial Economics}}, 16:391--411, 2024.

\bibitem[Ross et~al.(2024)Ross, Kim, and Lo]{RossKimLo2024}
Ross, Jillian, Yoon Kim, and Andrew~W. Lo.
\newblock LLM economicus? Mapping the behavioral biases of LLMs via utility theory.
\newblock \href{https://arxiv.org/abs/2408.02784}{\emph{Conference on Language Modeling}}, 2024.

\bibitem[Rossi and Utkus(2024)]{RossiUtkus2024}
Rossi, Alberto~G. and Stephen~P. Utkus.
\newblock The diversification and welfare effects of robo-advising.
\newblock \emph{Journal of Financial Economics}, 157:\penalty0 103869, 2024.

\bibitem[Rumpf et~al.(2026)Rumpf, Haliassos, Kosyakova, and Otter]{RumpfEtAl2026}
Rumpf, Matthias, Michael Haliassos, Tetyana Kosyakova, and Thomas Otter.
\newblock From humans to algorithms: How financial advice differs across professionals, peers, and LLMs.
\newblock \href{https://doi.org/10.2139/ssrn.6206500}{Working paper}, 2026.

\bibitem[Stolper and Walter(2019)]{StolperWalter2019}
Stolper, Oscar and Andreas Walter.
\newblock Birds of a feather: The impact of homophily on the propensity to
  follow financial advice.
\newblock \emph{Review of Financial Studies}, 32\penalty0 (2):\penalty0
  524--563, 2019.

\bibitem[Sun and Abraham(2021)]{SunAbraham2021}
Sun, Liyang and Sarah Abraham.
\newblock Estimating dynamic treatment effects in event studies with
  heterogeneous treatment effects.
\newblock \emph{Journal of Econometrics}, 225\penalty0 (2):\penalty0 175--199,
  2021.

\bibitem[Takayanagi et~al.(2025)Takayanagi, Izumi, Sanz-Cruzado, McCreadie, and Ounis]{TakayanagiEtAl2025}
Takayanagi, Takehiro, Kiyoshi Izumi, Javier Sanz-Cruzado, Richard McCreadie, and Iadh Ounis.
\newblock Are generative AI agents effective personalized financial advisors?
\newblock \href{https://doi.org/10.1145/3726302.3729897}{\emph{Proceedings of the 48th International ACM SIGIR Conference on Research and Development in Information Retrieval}}, pages 286--295, 2025.

\bibitem[Van Nieuwerburgh and Veldkamp(2010)]{VanNieuwerburghVeldkamp2010}
Van~Nieuwerburgh, Stijn and Laura Veldkamp.
\newblock Information acquisition and under-diversification.
\newblock \emph{Review of Economic Studies}, 77\penalty0 (2):\penalty0
  779--805, 2010.

\Needspace{3\baselineskip}
\bibitem[Verstyuk and Douglas(2025)]{VerstyukDouglas2025}
Verstyuk, Sergiy and Michael~R. Douglas.
\newblock Consumption and savings with large language model agents.
\newblock \href{https://doi.org/10.2139/ssrn.6037936}{Working paper}, December 2025; revised January 2026.

\bibitem[{von Gaudecker}(2015)]{VonGaudecker2015}
von~Gaudecker, Hans-Martin.
\newblock How does household portfolio diversification vary with financial
  literacy and financial advice?
\newblock \emph{Journal of Finance}, 70\penalty0 (2):\penalty0 489--507, 2015.

\bibitem[Welch(2022)]{Welch2022}
Welch, Ivo.
\newblock Simply better market betas.
\newblock \href{https://doi.org/10.1561/104.00000108}{\emph{Critical Finance Review}}, 11\penalty0 (1):\penalty0 37--64, 2022.

\end{thebibliography}
\end{document}